\documentclass[pdflatex,sn-mathphys-num]{sn-jnl}

\usepackage{graphicx}%
\usepackage{multirow}%
\usepackage{amsmath,amssymb,amsfonts}%
\usepackage{amsthm}%
\usepackage{mathrsfs}%
\usepackage[title]{appendix}%
\usepackage{xcolor}%
\usepackage{textcomp}%
\usepackage{manyfoot}%
\usepackage{booktabs}%
\usepackage{algorithm}%
\usepackage{algorithmicx}%
\usepackage{algpseudocode}%
\usepackage{listings}%
\usepackage{subcaption}
\usepackage{tikz}
\usetikzlibrary{positioning, arrows.meta, calc, decorations.pathreplacing}

\theoremstyle{thmstyleone}%
\theoremstyle{thmstyletwo}%

\theoremstyle{thmstylethree}%

\begin{document}
\title[Variational quantum computation of hyperfine structure and Zeeman splitting in hydrogen and  alkali atoms]{Variational quantum computation of hyperfine structure and Zeeman splitting in hydrogen and  alkali atoms}

\author[1]{\fnm{M. R. Sree} \sur{Devi}}
\author[2]{\fnm{A.} \sur{Ashik}}
\author*[1, 2, ]{\fnm{M.} \sur{Rohith}}\email{rohithmanayil@gcmalappuram.ac.in}

\affil[1]{\orgdiv{Quantum Systems Lab, Department of Physics}, \orgname{Government College Malappuram, University of Calicut}, \orgaddress{\city{Munduparamba}, \postcode{676509}, \state{Kerala}, \country{India}}}

\affil[2]{\orgdiv{Department of Physics}, \orgname{Government Arts and Science College, University of Calicut}, \orgaddress{\city{Kozhikode}, \postcode{673018}, \state{Kerala}, \country{India}}}

\abstract{This work explores variational quantum algorithms for studying the hyperfine structure and Zeeman splitting of hydrogen and selected alkali-metal isotopes in an external magnetic field. Atomic Hamiltonians incorporating hyperfine, electronic Zeeman, and nuclear Zeeman interactions are mapped onto qubit operators for quantum circuit simulation, using two qubits for hydrogen and three qubits for $^{6}$Li, $^{7}$Li, $^{23}$Na, $^{39}$K, and $^{87}$Rb. The Variational Quantum Eigensolver (VQE) is first applied to estimate magnetic-field-dependent ground-state energies, benchmarked against analytical Breit-Rabi solutions. The study is then extended to excited-state energy estimation via the Variational Quantum Deflation (VQD) method, which introduces overlap-based penalty terms to isolate higher-energy states from previously found lower-energy states. These spectra reveal the evolution of atomic level structures with applied magnetic field strength. To evaluate practical viability, the effects of energy relaxation ($T_1$) and dephasing ($T_2$) are analyzed to determine how decoherence impacts estimated energies and state fidelity. Circuit configurations and optimization demands of VQE and VQD are also compared to assess computational cost and scalability. Performed via classical quantum-state simulators rather than physical hardware, the results show strong agreement between variational estimates and analytical references, while noise models highlight how finite coherence times degrade accuracy. Overall, this study demonstrates the effectiveness of VQE and VQD for modeling atomic hyperfine systems and clarifies their computational requirements for future quantum hardware implementation.
}


\maketitle

\section{Introduction}\label{sec1}

Accurate description of atomic energy levels remains a long-standing problem in quantum physics, with wide-ranging applications in spectroscopy \cite{10.1093/nsr/nwaa216}, quantum metrology \cite{10.1093/nsr/nww013}, and emerging quantum technologies \cite{10.3389/frqst.2024.1426216}. Hyperfine interactions play an important role in determining atomic structure through the coupling between the magnetic moments of the nucleus and the electron. This interaction produces small but measurable energy-level splittings that depend on the intrinsic properties of the atom and external perturbations. When an external magnetic field is applied, the hyperfine levels undergo additional splitting due to the Zeeman interaction, resulting in a field-dependent energy spectrum. For hydrogen and alkali atoms containing a single valence electron, this behaviour is described by the Breit--Rabi formulation \cite{wang2025geometricinterpretationhyperfinebreitrabi}, which provides a theoretical description of the transition from the weak-field Zeeman regime to the hyperfine Paschen--Back regime \cite{10.1098/rspa.1938.0114}.

The energy eigenvalues of these systems can be obtained analytically or through numerical matrix diagonalization. Although these approaches provide accurate results for relatively small systems, their computational requirements increase with the dimension of the Hilbert space and the inclusion of additional interactions. This motivates the investigation of alternative computational methods for studying quantum systems. Quantum computing \cite{Gill_2025} offers a different approach by representing quantum states using qubits and exploiting quantum superposition and entanglement. In particular, quantum algorithms provide a framework for exploring physical systems whose quantum behaviour becomes increasingly difficult to handle using conventional computational methods.

Among the quantum algorithms developed for near-term devices, the Variational Quantum Eigensolver (VQE) \cite{Peruzzo_2014} has received considerable attention for estimating ground-state energies. VQE follows a hybrid quantum--classical approach in which a parameterized quantum circuit \cite{Wetering_2025} prepares a trial state, while a classical optimizer \cite{mohammad2025hopsorobustclassicaloptimizer} updates the circuit parameters to minimize the expectation value of the system Hamiltonian. Its relatively shallow circuit structure and flexible optimization procedure make it suitable for investigating quantum systems on noisy intermediate-scale quantum (NISQ) devices \cite{9259985}. VQE has been applied in several areas, including quantum chemistry \cite{deoptimization,PhysRevResearch.3.043121,qing2023use}, condensed matter physics \cite{Farajollahpour_QuantumAlgorithmSoftware}, and spin systems \cite{spin}.

While ground-state energy estimation is an important application of VQE, the investigation of excited states is equally relevant for understanding the complete energy-level structure of atomic systems. In particular, the magnetic-field dependence of excited states provides additional information about the evolution of hyperfine and Zeeman energy levels. The conventional VQE algorithm is primarily designed to identify the lowest-energy eigenstate and therefore requires an extension to estimate higher-energy states. The Variational Quantum Deflation (VQD)\cite{Higgott2019variationalquantum} method addresses this problem by introducing overlap-based penalty terms into the cost function. These terms discourage the optimization from returning states that have already been identified, allowing excited-state energies to be estimated successively. The reliability of VQD therefore depends on the accuracy of the previously optimized states and the appropriate selection of the overlap-penalty parameters. Thus, combining VQE and VQD provides a means of investigating both ground and excited state properties within a variational quantum framework.

Apart from energy accuracy, the computational requirements of these algorithms are also important when considering their application to larger quantum systems. The number of qubits, circuit depth, variational parameters, and optimization evaluations all contribute to the overall computational effort. In particular, excited-state calculations using VQD require additional optimization steps because previously determined lower-energy states must be accounted for during subsequent calculations. An assessment of these requirements is therefore useful for understanding the practical limitations and potential scalability of variational quantum algorithms.

In this work, we investigate the application of the variational quantum eigensolver (VQE) to the hyperfine structure and Zeeman splitting of hydrogen ($^{1}\text{H}$) and selected alkali-metal isotopes, namely $^{6}\text{Li}$, $^{7}\text{Li}$, $^{23}\text{Na}$, $^{39}\text{K}$, and $^{87}\text{Rb}$. While Martin and Martin~\cite{mappingMartin_2026} recently examined the hyperfine interaction using VQE, their study focused on a zero-field, two-qubit spin-$1/2$ coupling ($H = A\vec{S}_{1}\cdot\vec{S}_{2}$) with a single-parameter, symmetry-restricted ansatz and a single two-qubit decoherence estimate, noting higher-spin nuclei, hardware-efficient ansätze, and excited-state methods as future directions. Moreover, because exact classical diagonalization of these low-dimensional Breit--Rabi Hamiltonians ($d=4$ for $^{1}\text{H}$, $d=6$ for $^{6}\text{Li}$, and $d=8$ for $I=3/2$ isotopes such as $^{7}\text{Li}$, $^{23}\text{Na}$, $^{39}\text{K}$, and $^{87}\text{Rb}$) takes only microseconds, no quantum computational advantage is claimed here; instead, this study systematically advances across multi-isotope magnetic-field regimes, excited-state spectroscopy, subspace-padding treatment, and comparative noise sensitivity. The atomic Hamiltonians are mapped onto qubit Hamiltonians~\cite{mappingMartin_2026,fermiontoqubit} using Pauli operators, with parameterized quantum circuits constructed for each Hilbert-space dimension and benchmarked against analytical Breit--Rabi solutions across external magnetic fields. Extending beyond ground-state VQE, we employ variational quantum deflation (VQD) to reconstruct full excited-state energy levels for $^{1}\text{H}$ and alkali atoms across the crossover from the Zeeman regime to the Paschen--Back transition, including handling unphysical subspace padding in odd-dimensional $^{6}\text{Li}$ ($d=6$) without penalty-term leakage into physical eigenstates. We further evaluate comparative decoherence scaling under energy relaxation ($T_1$) and dephasing ($T_2$) noise~\cite{Paladino_2011} on ground-state energies and state fidelities, and compare the circuit configurations and optimization requirements of VQE and VQD across $^{1}\text{H}$ and $^{87}\text{Rb}$ using classical quantum-state simulation frameworks.

The remainder of this manuscript is organized as follows. Section~\ref{sec2} presents the theoretical description of hyperfine structure and Zeeman interactions in hydrogen and alkali atoms. Section~\ref{Sec3} describes the VQE framework, including qubit mapping, variational ansatz construction, and the classical optimization procedures used in the calculations, while Appendix~\ref{AppendixA} provides detailed derivations  of qubit mapping for rubidium and $^{6}\text{Li}$. Section~\ref{Sec4} examines the effects of relaxation and dephasing noise on the ground-state energy calculations for hydrogen and $^{87}\text{Rb}$. Section~\ref{sec:vqd} introduces the VQD method and discusses its application to excited-state energy estimation, with supplementary plots depicted in Appendix~\ref{AppendixB}. Section~\ref{sec:computational_resources} presents the computational resources and circuit configurations used in the VQE and VQD simulations, together with a discussion of their computational requirements and scalability. Finally, Section~\ref{Sec7} summarizes the main findings and presents the conclusions of this work.

\section{Hyperfine structure and Zeeman effect}\label{sec2}

The hyperfine structure of atoms arises from the interaction between the magnetic moments of the nucleus and the bound electron. Although considerably weaker than the fine-structure interaction, the hyperfine interaction produces measurable energy splittings that are fundamental to precision spectroscopy \cite{PRXQuantum.4.040301}, atomic physics \cite{PhysRevA.102.052834}, quantum sensing, and quantum information processing \cite{quantumdot}. The application of an external magnetic field further splits these hyperfine levels through the Zeeman interaction, producing a magnetic-field-dependent energy spectrum. The Breit--Rabi Hamiltonian accurately describes these energy levels for hydrogen \cite{dickson1991breit} and alkali atoms containing a single valence electron \cite{rubidium}. In this section, we briefly review the hyperfine interaction and Zeeman effect in hydrogen and alkali atoms, which constitute the physical systems investigated in this work.
\subsection{Hydrogen atom}

Hydrogen is the simplest atomic system and has played a central role in the development of quantum mechanics and precision spectroscopy. Owing to its single-electron configuration, theoretical predictions for hydrogen can be compared with experiments at extremely high precision. The ground-state electronic configuration is $1S_{1/2}$, for which the orbital angular momentum is $L=0$. Consequently, the total electronic angular momentum is determined solely by the electron spin, $S=\frac{1}{2}.$
The proton, which forms the nucleus of hydrogen, also possesses an intrinsic spin $I=\frac{1}{2}$, together with an associated magnetic dipole moment. The magnetic interaction between the electron and proton magnetic moments produces the hyperfine structure of the hydrogen ground state.

The hyperfine interaction arises from the coupling between the magnetic field generated by the electron and the magnetic dipole moment of the proton. Since both particles possess spin $1/2$, the interaction is described by the scalar product of the corresponding spin operators,

\begin{equation}
H_{\mathrm{hf}}
=
A\,\mathbf{I}\cdot\mathbf{S},
\label{eq:Hhf_H}
\end{equation}

where $A$ denotes the magnetic dipole hyperfine coupling constant, $\mathbf{I}$ is the nuclear spin operator, and $\mathbf{S}$ is the electron spin operator.

The total angular momentum of the coupled atom is given by $\mathbf{F}=\mathbf{I}+\mathbf{S}$, which can take the values $F=1$ and $F=0$. These correspond to the triplet ($F=1$) and singlet ($F=0$) hyperfine states, respectively. Consequently, the degeneracy of the ground state is lifted, resulting in two distinct energy levels separated by approximately $\Delta\nu_{\mathrm{hf}}=1420.405751~\mathrm{MHz}$, corresponding to the well-known 21-cm transition of hydrogen. This transition has profound importance in radio astronomy \cite{hydrogen,cosmic}, where it is widely used to investigate the structure and dynamics of interstellar neutral hydrogen, and also serves as a benchmark for testing theoretical models of atomic interactions.

Using the angular momentum identity

\begin{equation}
\mathbf{I}\cdot\mathbf{S}
=
\frac{1}{2}
\left[
F(F+1)-I(I+1)-S(S+1)
\right],
\end{equation}

the hyperfine energies may be obtained directly from Eq.~(\ref{eq:Hhf_H}), yielding two discrete energy levels corresponding to the singlet and triplet states.

When an external magnetic field $\mathbf{B}$ is applied, both the electron and the proton interact with the field through their respective magnetic moments. This interaction gives rise to the anomalous Zeeman effect, and the corresponding Zeeman Hamiltonian is

\begin{equation}
H_{\mathrm{Z}}
=
g_J\mu_BBS_z
-
g_I\mu_NBI_z,
\label{eq:zee_hy}
\end{equation}

where $g_J$ and $g_I$ denote the electron and proton $g$-factors, respectively, $\mu_B$ is the Bohr magneton, $\mu_N$ is the nuclear magneton, and $S_z$ and $I_z$ are the spin operators projected along the direction of the magnetic field.

The complete Hamiltonian describing the hydrogen ground state is therefore

\begin{equation}
H
=
A\,\mathbf{I}\cdot\mathbf{S}
+
g_J\mu_BBS_z
-
g_I\mu_NBI_z,
\label{eq:Htotal_H}
\end{equation}

where the first term represents the hyperfine interaction, whereas the remaining terms account for the interaction of the electron and nuclear magnetic moments with the external magnetic field.

For weak magnetic fields, the hyperfine interaction dominates the Zeeman interaction, and the eigenstates are conveniently labelled by the quantum numbers $F$ and $m_F$. In this regime, the magnetic field produces an approximately linear splitting of the hyperfine levels. As the field strength increases, the Zeeman interaction becomes comparable to the hyperfine coupling, leading to nonlinear shifts in the energy spectrum. Eventually, in the high-field limit, the electron and nuclear spins become nearly decoupled, marking the onset of the hyperfine Paschen--Back regime.

\subsection{Alkali atoms}

Alkali-metal atoms ($^{6}\mathrm{Li}$, $^{7}\mathrm{Li}$, $^{23}\mathrm{Na}$, $^{39}\mathrm{K}$, and $^{87}\mathrm{Rb}$) serve as essential platforms for quantum technologies, precision metrology, and atomic clocks \cite{clock}. Each possesses a single valence electron occupying an outer $ns$ orbital outside a closed-shell core:

\begin{align}
^{6,7}\mathrm{Li} &: [\mathrm{He}]\,2s^{1}, &
^{23}\mathrm{Na} &: [\mathrm{Ne}]\,3s^{1}, &
^{39}\mathrm{K} &: [\mathrm{Ar}]\,4s^{1}, &
^{87}\mathrm{Rb} &: [\mathrm{Kr}]\,5s^{1}.
\end{align}

Because the core electrons contribute zero net angular momentum, the ground-state electronic properties are determined entirely by the valence electron ($L=0$, $S=1/2$, yielding $J=1/2$). The nuclear spin quantum numbers depend on the isotope:

\begin{equation}
I = 
\begin{cases} 
1 & \text{for } ^{6}\mathrm{Li}, \\[4pt]
\frac{3}{2} & \text{for } ^{7}\mathrm{Li},\, ^{23}\mathrm{Na},\, ^{39}\mathrm{K},\, ^{87}\mathrm{Rb}.
\end{cases}
\end{equation}

For $^{6}\mathrm{Li}$ ($I=1$), the Hilbert space dimension is $(2J+1)(2I+1) = 6$. For the $I=3/2$ isotopes, the Hilbert space dimension is 8. Both 6  and 8 dimensional state spaces fit naturally within a standard 3 qubit register ($2^3 = 8$), providing a unified encoding scheme across all five species.

The ground state energy structure in an external magnetic field $B$ directed along the $z$ axis is governed by the combined hyperfine and Zeeman Hamiltonian:

\begin{equation}
H = A\,\mathbf{I}\cdot\mathbf{J} + g_J\mu_B B J_z - g_I\mu_N B I_z,
\label{eq:alkali_total}
\end{equation}

In the absence of an external magnetic field ($B=0$), the coupling between the nuclear angular momentum $\mathbf{I}$ and the electronic angular momentum $\mathbf{J}$ leads to the hyperfine splitting of the ground state. For $^{6}\mathrm{Li}$, with nuclear spin $I=1$, the total angular momentum $\mathbf{F}=\mathbf{I}+\mathbf{J}$ can take the values $F=3/2$ and $F=1/2$, corresponding to four and two magnetic sublevels, respectively. Similarly, for isotopes with $I=3/2$, such as $^{7}\mathrm{Li}$, the allowed values are $F=2$ and $F=1$, corresponding to five and three magnetic sublevels, respectively. The zero-field energy shifts are determined via the angular momentum identity $\mathbf{I}\cdot\mathbf{J} = \frac{1}{2}\left[F(F+1) - I(I+1) - J(J+1)\right]$.

When an external magnetic field $B$ is applied, the magnetic sublevels exhibit linear Zeeman splitting in the weak-field regime, where states remain well-characterized by $|F, m_F\rangle$. As $B$ increases, the Zeeman terms become comparable to the hyperfine coupling, inducing nonlinear level shifts and state mixing. At high fields, the system transitions into the hyperfine Paschen--Back regime, where electronic and nuclear spins decouple into the $|m_J, m_I\rangle$ basis. 

By mapping these 6 and 8 level manifolds onto a 3 qubit register, the VQE framework can be applied across all five alkali species, with the variational ansatz and parameterization chosen according to the specific atomic system while updating the relevant atomic constants $A$, $g_I$, and $g_J$. The magnetic-field dependence of the hyperfine energy levels is described by the Breit--Rabi formula, which provides the exact analytical solution for atoms with $J=\frac{1}{2}$. The Breit--Rabi formula is given by \cite{wang2025geometricinterpretationhyperfinebreitrabi}

\begin{equation}
E_{\pm}(m_F,B)
=
-\frac{h\Delta\nu}{2(2I+1)}
-
\mu_Ng_Im_FB
\pm
\frac{h\Delta\nu}{2}
\sqrt{
1+
\frac{2m_Fx}{I+J}
+
x^2
},
\label{eq:breit_rabi}
\end{equation}

where

\begin{equation}
x
=
\frac{\left(-g_J\mu_B+g_I\mu_N\right)B}
{h\Delta\nu},
\label{eq:breit_rabi_x}
\end{equation}

and the zero-field hyperfine splitting frequency $\Delta\nu$ is related to $A$ via

\begin{equation}
h\Delta\nu
=
A\left(I+\frac{1}{2}\right).
\label{eq:hyperfine_splitting}
\end{equation}

Here, $m_F$ is the projection of the total angular momentum along the magnetic field direction. The '$+$' and '$-$' signs correspond to the upper ($F=I+\frac{1}{2}$) and lower ($F=I-\frac{1}{2}$) hyperfine manifolds, respectively.

The magnetic-field dependence of ground-state hyperfine levels in single-valence-electron ($J=\frac{1}{2}$) systems is evaluated numerically via the Breit--Rabi formulation, which accurately predicts the evolution of energy eigenvalues across the full range of experimentally relevant magnetic fields. Owing to its precision and strong agreement with high-resolution spectroscopic measurements, the Breit--Rabi Hamiltonian serves as a benchmark theoretical model across the entire $J=\frac{1}{2}$ family. In this work, the numerically calculated Breit--Rabi energy spectra provide exact reference benchmarks for validating the performance and fidelity of the Variational Quantum Eigensolver (VQE) across hydrogen ($^{1}\mathrm{H}$) and the alkali-metal isotopes $^{6}\mathrm{Li}$, $^{7}\mathrm{Li}$, $^{23}\mathrm{Na}$, $^{39}\mathrm{K}$, and $^{87}\mathrm{Rb}$.

\section{Variational Quantum Eigensolver}
\label{Sec3}

The Variational Quantum Eigensolver (VQE) is a hybrid quantum--classical algorithm for estimating the ground-state energy of a quantum system. It combines a parameterized quantum circuit for trial-state preparation with a classical optimizer that minimizes the measured energy. This shallow-circuit architecture makes VQE suitable for noisy intermediate-scale quantum (NISQ) devices and provides an alternative to deeper algorithms such as quantum phase estimation.

The theoretical basis of VQE is the Rayleigh--Ritz variational principle \cite{griffiths_qm_2018}, which states that for any normalized trial state $|\psi\rangle$,

\begin{equation}
E[\psi]
=
\langle\psi|H|\psi\rangle
\geq E_0,
\label{eq:variational}
\end{equation}

where $H$ is the system Hamiltonian and $E_0$ is its exact ground-state energy. Thus, minimizing the expectation value of the Hamiltonian with respect to a suitable trial state provides an approximation to the ground-state energy.

In VQE, the Hamiltonian is expressed as a linear combination of Pauli operators,

\begin{equation}
H=\sum_i c_iP_i,
\label{eq:pauli_sum}
\end{equation}

where $c_i$ are real coefficients and $P_i$ are tensor products of single-qubit Pauli operators. A parameterized quantum circuit prepares the trial state,

\begin{equation}
|\psi(\boldsymbol{\theta})\rangle
=
U(\boldsymbol{\theta})|0\rangle,
\end{equation}

where $\boldsymbol{\theta}$ denotes the variational parameters. The corresponding energy expectation value is

\begin{equation}
E(\boldsymbol{\theta})
=
\langle\psi(\boldsymbol{\theta})|H|\psi(\boldsymbol{\theta})\rangle
=
\sum_i c_i
\langle\psi(\boldsymbol{\theta})|P_i|\psi(\boldsymbol{\theta})\rangle.
\label{eq:vqe_energy}
\end{equation}

The Pauli expectation values are evaluated on the quantum processor and combined according to Eq.~\eqref{eq:vqe_energy}. A classical optimizer then updates the parameters to minimize the energy,

\begin{equation}
\boldsymbol{\theta}^{*}
=
\arg\min_{\boldsymbol{\theta}}E(\boldsymbol{\theta}),
\end{equation}

and the resulting $E(\boldsymbol{\theta}^{*})$ gives the VQE estimate of the ground-state energy. The procedure therefore consists of four main steps: Pauli decomposition of the Hamiltonian, variational state preparation, expectation-value measurement, and classical parameter optimization.

In this work, VQE is applied to the  hydrogen ($^{1}\mathrm{H}$) and the alkali-metal isotopes $^{6}\mathrm{Li}$, $^{7}\mathrm{Li}$, $^{23}\mathrm{Na}$, $^{39}\mathrm{K}$, and $^{87}\mathrm{Rb}$. The Hamiltonians are mapped onto two and three qubit registers and implemented using Qiskit with the BFGS and COBYLA optimizer. The resulting variational energies are compared with the exact eigenvalues obtained by Breit-Rabi equation over a range of external magnetic fields. 
\subsection{Qubit mapping}

Quantum computers operate on qubits, whereas the Breit--Rabi Hamiltonian is naturally expressed in terms of electronic and nuclear angular momentum operators. Consequently, before implementing the Hamiltonian within the Variational Quantum Eigensolver (VQE) framework, it must be transformed into an equivalent qubit Hamiltonian expressed as a linear combination of Pauli operators. In this work, the Hamiltonian is first constructed in matrix form and subsequently mapped onto a qubit operator using Qiskit's \texttt{SparsePauliOp.from\_operator()} routine, which automatically decomposes the Hamiltonian into a weighted sum of Pauli strings. This mapping establishes a direct correspondence between the physical spin degrees of freedom and the computational basis of the quantum processor, making the Hamiltonian directly compatible with VQE simulations.

The transformation consists of expressing the angular momentum operators in terms of Pauli matrices, constructing the tensor-product representation of the coupled spin system, and rewriting the complete Hamiltonian as a linear combination of Pauli strings. The resulting qubit Hamiltonian can then be implemented directly on a quantum circuit \cite{nielsen_chuang_2010}.
\subsubsection{Hydrogen}

Combining the hyperfine and Zeeman interactions, the complete physical Hamiltonian is given by Eq.~\ref{eq:Htotal_H}. Since both the electron and proton are spin $\frac{1}{2}$ particles, their four-dimensional Hilbert space is spanned by the basis $\{|\uparrow\uparrow\rangle, |\uparrow\downarrow\rangle, |\downarrow\uparrow\rangle, |\downarrow\downarrow\rangle\}$, allowing an exact representation using a two-qubit system.

Expressing the angular momentum operators via Pauli matrices ($J_k = \frac{1}{2}\sigma_k^{(e)}$ and $I_k = \frac{1}{2}\sigma_k^{(p)}$ for $k \in \{x,y,z\}$), the hyperfine interaction becomes:
\begin{equation}
H_{\mathrm{hfs}} = \frac{A}{4} \left( \sigma_x^{(e)}\sigma_x^{(p)} + \sigma_y^{(e)}\sigma_y^{(p)} + \sigma_z^{(e)}\sigma_z^{(p)} \right).
\end{equation}

Similarly, converting the electron and proton Zeeman interactions yields $\frac{\mu_B g_J B }{2}\sigma_z^{(e)}$ and $-\frac{\mu_N g_I B }{2}\sigma_z^{(p)}$, respectively. Combining these contributions produces the complete two-qubit Hamiltonian:
\begin{equation}
H = \frac{A}{4} \sum_{k=x,y,z} \sigma_k^{(e)}\sigma_k^{(p)} + \frac{\mu_B g_J B}{2}\sigma_z^{(e)} - \frac{\mu_N g_I B}{2}\sigma_z^{(p)}.
\end{equation}

\begin{figure}[htbp]
\centering
\includegraphics[width=0.7\textwidth]{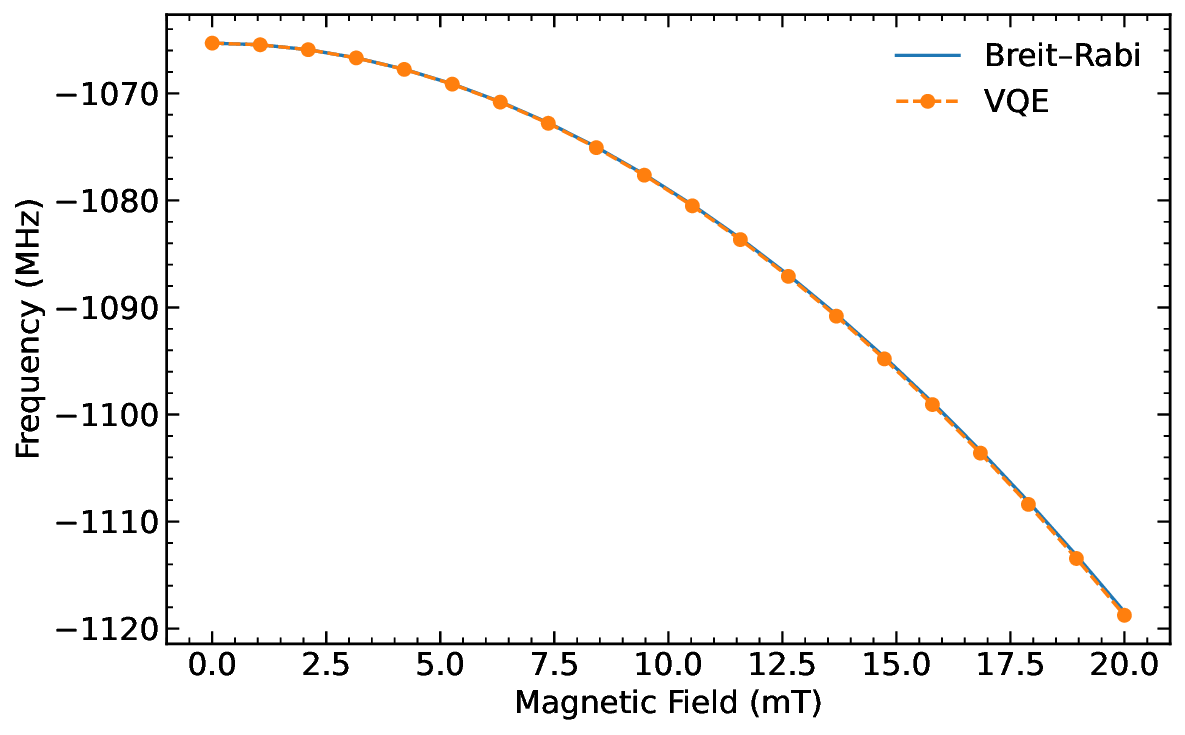}
\caption{Comparison between the exact Breit--Rabi ground-state energy and the VQE-derived energy for hydrogen, demonstrating accurate ground-state tracking across magnetic fields.}
\label{fig:HGroundTracking}
\end{figure}

Adopting standard quantum computing notation ($X=\sigma_x$, $Y=\sigma_y$, $Z=\sigma_z$), the Hamiltonian simplifies to a compact tensor-product form:
\begin{equation}
H = c_1(X\otimes X + Y\otimes Y + Z\otimes Z) + c_2(Z\otimes I) + c_3(I\otimes Z),
\label{eq:Hqubit}
\end{equation}
where the coefficients are defined as:
\begin{equation}
c_1 = \frac{A}{4}, \quad 
c_2 = \frac{\mu_B g_J B }{2}, \quad 
c_3 = -\frac{\mu_N g_I B }{2}.
\end{equation}

Equation~(\ref{eq:Hqubit}) expresses the hydrogen Hamiltonian natively in terms of Pauli strings compatible with quantum frameworks such as Qiskit. This formulation serves as the input for the Variational Quantum Eigensolver (VQE), where expectation values are minimized using a parameterized quantum circuit to obtain the ground-state energy as a function of the external magnetic field.
\subsubsection{Alkali atoms}

Unlike hydrogen, the alkali isotopes ($^{7}$Li, $^{23}$Na, $^{39}$K, and $^{87}$Rb) possess an electronic angular momentum $J=\frac{1}{2}$ and a nuclear spin $I=\frac{3}{2}$. The combined 8-dimensional Hilbert space ($4 \times 2 = 8$) is mapped exactly onto three qubits ($2^3 = 8$), utilizing two qubits to encode the 4-dimensional nuclear spin states and one qubit for the electron spin.

\begin{table}[htbp]
\caption{Encoding of the nuclear spin states ($I=\frac{3}{2}$) and electron spin states into computational basis states.}
\label{tab:nuclear_mapping}
\begin{tabular}{cc|cc}
\toprule
Nuclear state ($m_I$) & Two-qubit state & Electron state ($m_J$) & Qubit state \\
\midrule
$+\frac{3}{2}$ & $|00\rangle$ & $+\frac{1}{2}$ & $|0\rangle$ \\
$+\frac{1}{2}$ & $|01\rangle$ & $-\frac{1}{2}$ & $|1\rangle$ \\
$-\frac{1}{2}$ & $|10\rangle$ & & \\
$-\frac{3}{2}$ & $|11\rangle$ & & \\
\bottomrule
\end{tabular}
\end{table}

\begin{figure*}[tp]
\centering
\setlength{\tabcolsep}{0pt}

\begin{subfigure}[t]{0.4955\textwidth}
    \centering
    \includegraphics[width=\linewidth,height=0.28\textheight,keepaspectratio]{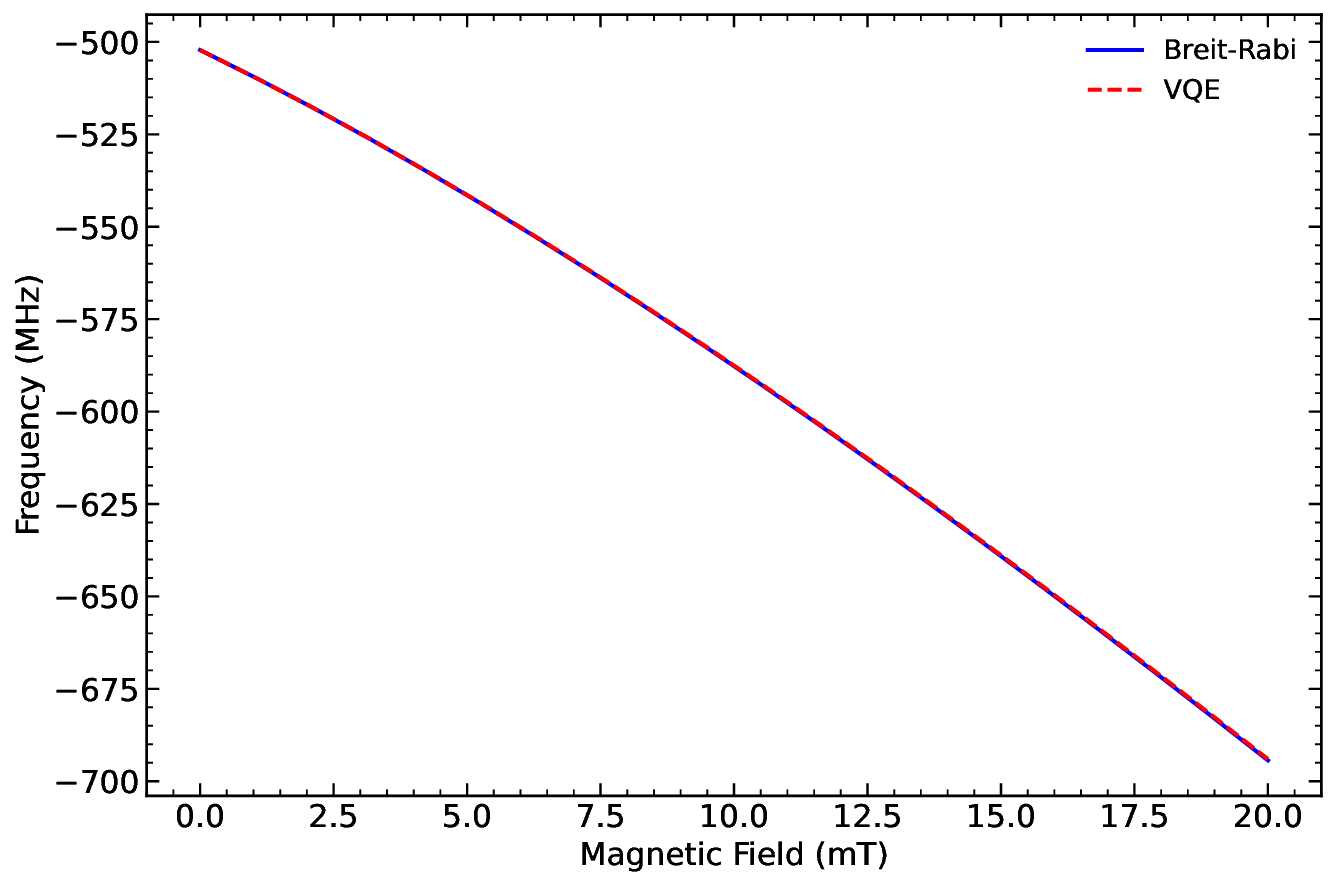}
    \caption{$^{7}$Li}
    \label{fig:Li_ground}
\end{subfigure}%
\hfill
\begin{subfigure}[t]{0.4955\textwidth}
    \centering
    \includegraphics[width=\linewidth,height=0.28\textheight,keepaspectratio]{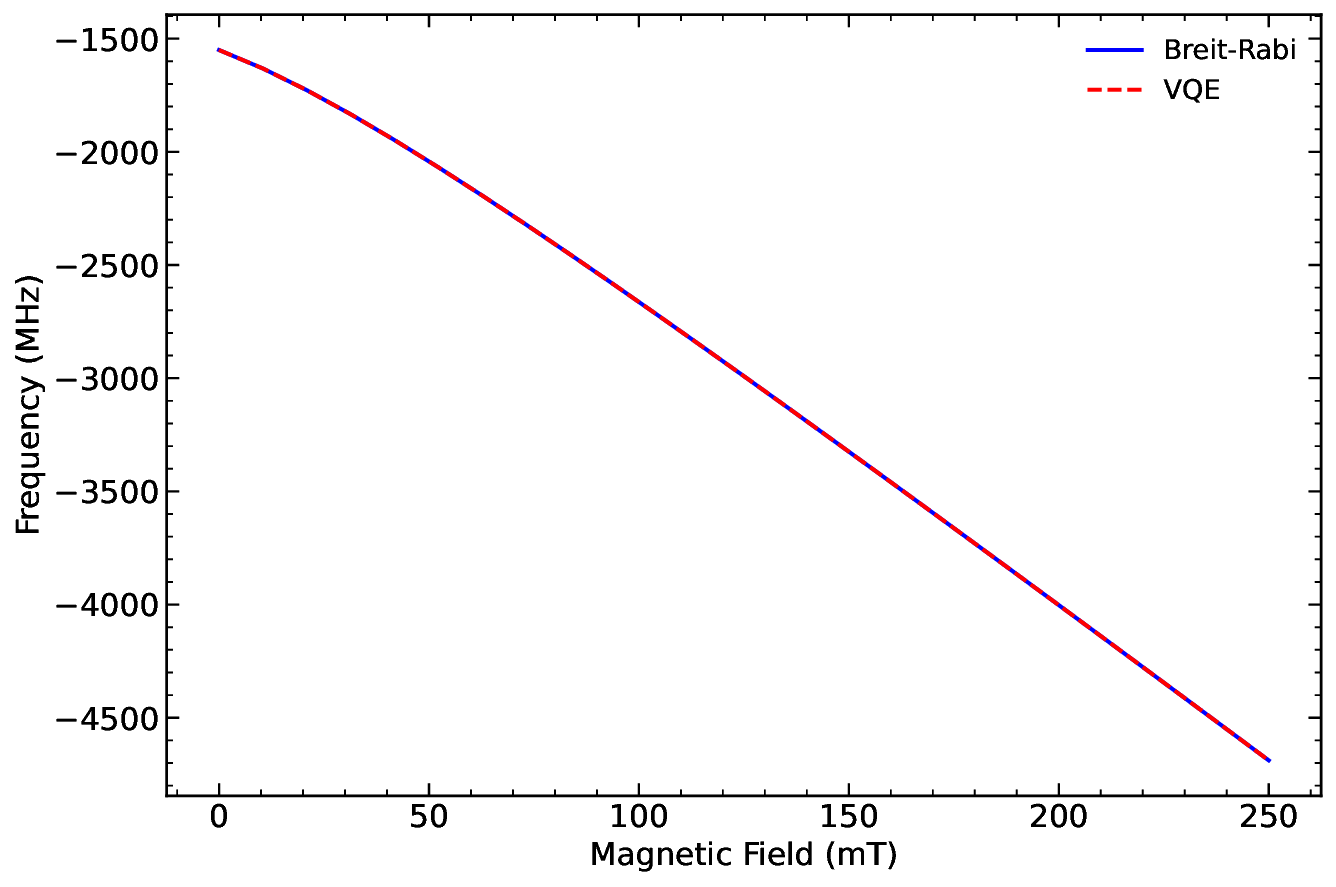}
    \caption{$^{23}$Na}
    \label{fig:Na_ground}
\end{subfigure}

\vspace{0.2cm}

\begin{subfigure}[t]{0.4955\textwidth}
    \centering
    \includegraphics[width=\linewidth,height=0.28\textheight,keepaspectratio]{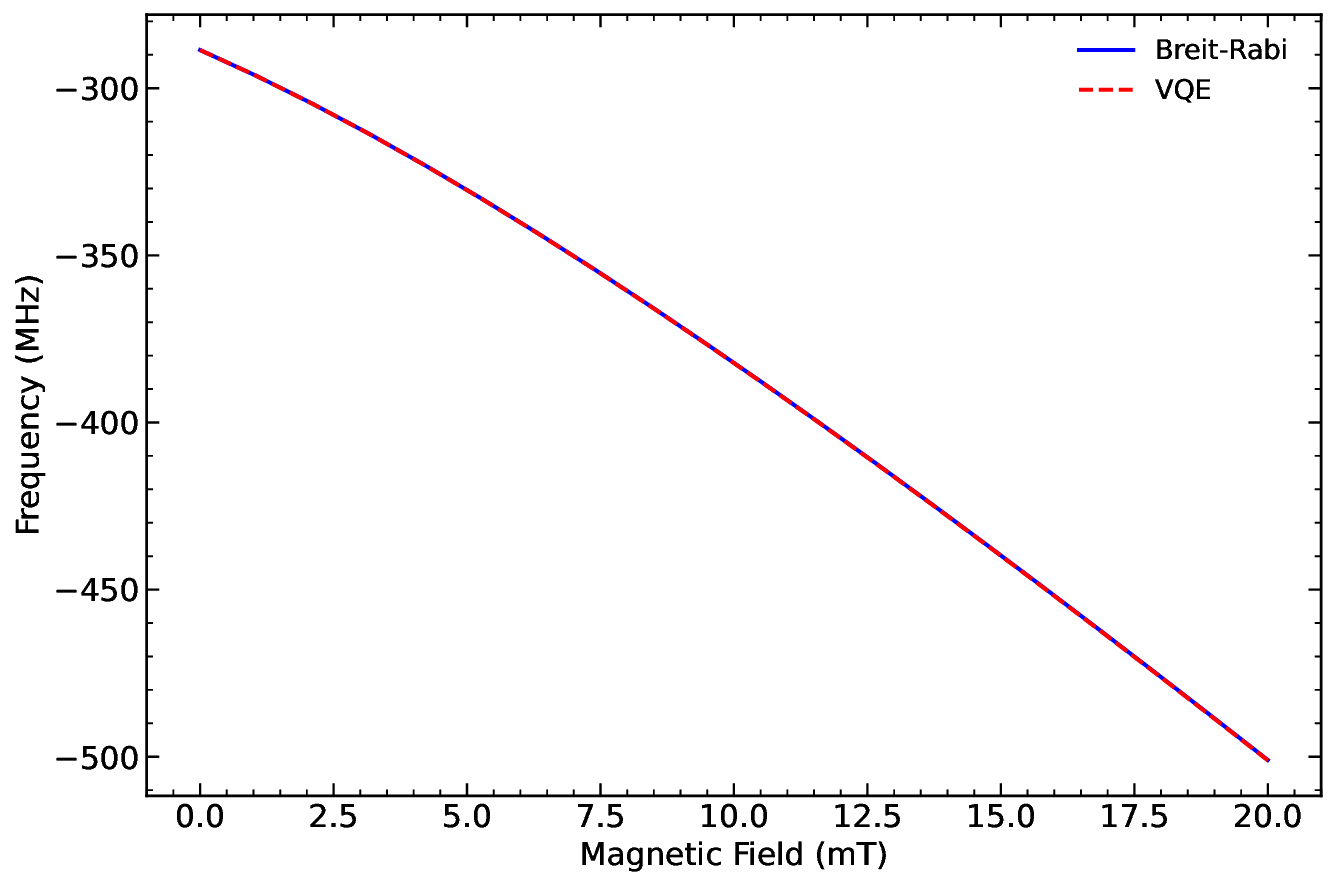}
    \caption{$^{39}$K}
    \label{fig:K_ground}
\end{subfigure}%
\hfill
\begin{subfigure}[t]{0.4955\textwidth}
    \centering
    \includegraphics[width=\linewidth,height=0.28\textheight,keepaspectratio]{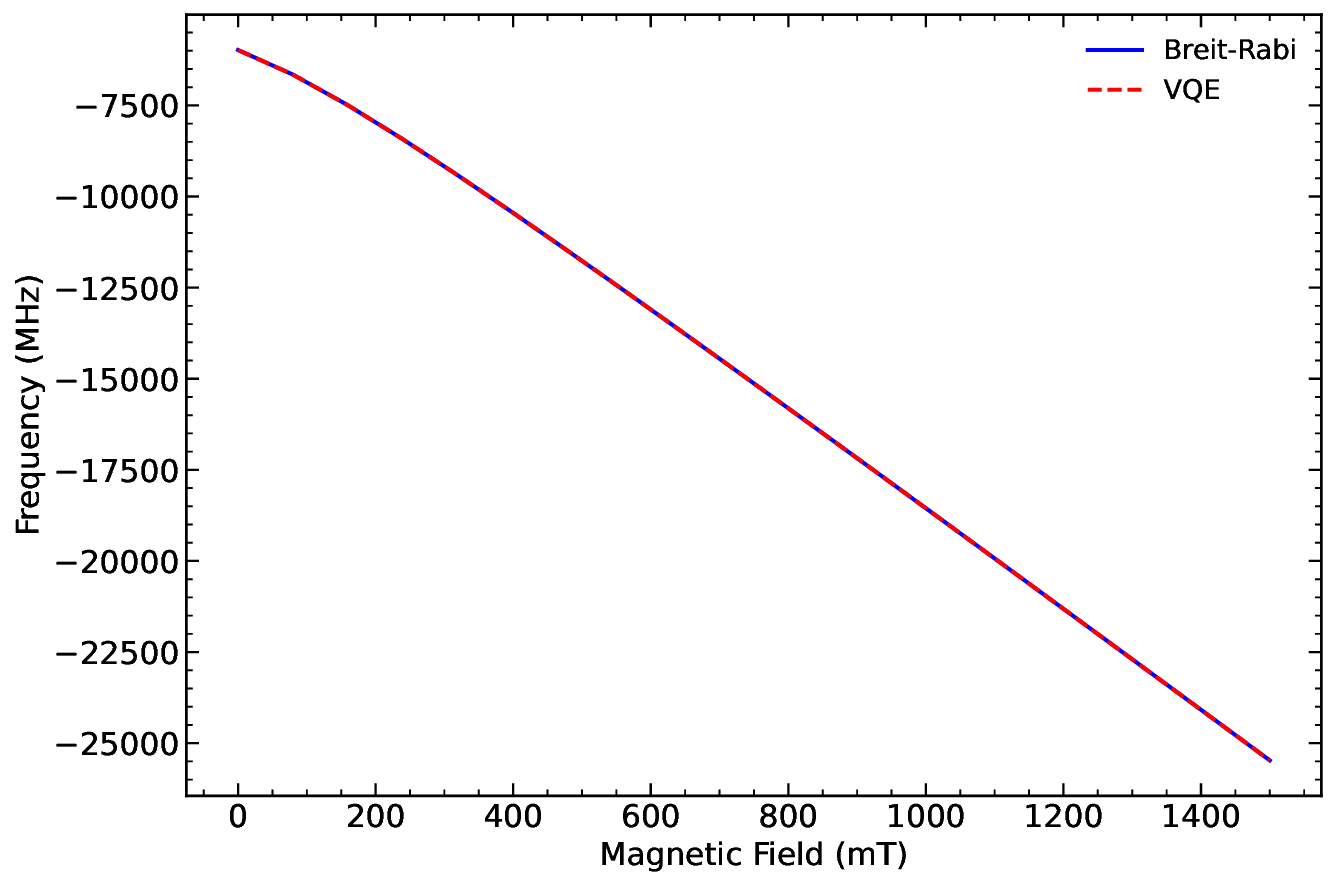}
    \caption{$^{87}$Rb}
    \label{fig:Rb_ground}
\end{subfigure}

\caption{Comparison between the exact Breit--Rabi ground-state energies and the VQE-computed ground-state energies for representative alkali isotopes.}
\label{fig:alkali_ground}
\end{figure*}

Using the state mappings in Tables~\ref{tab:nuclear_mapping} , the nuclear and electronic spin operators are decomposed into tensor products of Pauli operators. Substituting these into the hyperfine and Zeeman interactions from Eq.~\ref{eq:alkali_total} yields the universal three-qubit Hamiltonian:

\begin{align}
H =&\; c_1(IXX+IYY) + c_2(XXX+YXY+YYX-XYY) \nonumber\\ 
& + c_3IZZ + c_4ZIZ + c_5IIZ + c_6ZII + c_7IZI,
\label{eq:alkali_qubit}
\end{align}
where the coefficients are given by:
\begin{align}
c_1 &= \frac{A\sqrt{3}}{4}, \quad c_2 = \frac{A}{4}, \quad c_3 = \frac{A}{4}, \quad c_4 = \frac{A}{2}, \\
c_5 &= \frac{\mu_B g_J B}{2}, \quad c_6 = -\mu_N g_I B, \quad c_7 = -\frac{\mu_N g_I B}{2}.
\end{align}

Because $^{7}$Li, $^{23}$Na, $^{39}$K, and $^{87}$Rb share identical angular momentum values ($J=\frac{1}{2}$, $I=\frac{3}{2}$), the operator structure of Eq.~(\ref{eq:alkali_qubit}) remains invariant across all four species. Species-specific properties enter solely through experimentally measured atomic constants ($A, g_I, g_J$). Compatible with Qiskit and shared variational ansatze, this VQE setup computes magnetic-field hyperfine spectra with analytical Breit–Rabi curves providing exact benchmarks.

\subsubsection{Lithium-6 ($^{6}\text{Li}$)}
In contrast to the $I=\frac{3}{2}$ alkali isotopes, $^{6}\text{Li}$ possesses a nuclear spin of $I=1$. With electronic angular momentum $J=\frac{1}{2}$, the combined physical Hilbert space has dimension $(2I+1)(2J+1) = 3 \times 2 = 6$. Because $2^2 < 6 \le 2^3 = 8$, this six-dimensional physical manifold cannot be represented on two qubits alone and is instead embedded into a three-qubit register, where two qubits ($|q_2 q_1\rangle$) encode the nuclear spin states and the third qubit ($|q_0\rangle$) encodes the electron spin state.

The three physical nuclear spin projections ($m_I \in \{+1, 0, -1\}$) are mapped onto three computational basis states of $|q_2 q_1\rangle$ as shown in Table~\ref{tab:li6_nuclear_mapping}, leaving the fourth two-qubit state $|11\rangle$ as an unphysical padding state. Tensoring this mapping with the electron qubit $|q_0\rangle$ yields the combined three-qubit mapping $|m_I, m_J\rangle \rightarrow |q_2 q_1 q_0\rangle$, in which the six physical states are paired with the two unphysical padding states $|110\rangle$ and $|111\rangle$, as summarized in Table~\ref{tab:li6_combined_mapping}. When constructing the eight-dimensional matrix representation of the nuclear and full atomic operators, zero entries on the padding subspace would leave $|110\rangle$ and $|111\rangle$ with zero diagonal energy ($E=0$), placing unphysical modes inside the energy range of the physical hyperfine--Zeeman levels. Assigning a positive energy penalty $V_{\text{pad}} > 0$ to the $|110\rangle$ and $|111\rangle$ diagonal entries in the eight-dimensional Hamiltonian shifts the unphysical subspace well above the physical energy spectrum, preventing the variational optimization from collapsing onto unphysical padding states while preserving the exact physical eigenvalues on the six-dimensional subspace:
\begin{align}
H_{\text{pen}} &= V_{\text{pad}} \left( |110\rangle\langle 110| + |111\rangle\langle 111| \right) \nonumber\\
&= \frac{V_{\text{pad}}}{4} \left( I \otimes I \otimes I - I \otimes Z \otimes I - Z \otimes I \otimes I + Z \otimes Z \otimes I \right),
\label{eq:li6_penalty}
\end{align}
where $|110\rangle\langle 110| + |111\rangle\langle 111| = |11\rangle\langle 11| \otimes I_2 = \left(\frac{I - Z}{2} \otimes \frac{I - Z}{2}\right) \otimes I$.

\begin{table}[htbp]
\centering
\caption{Encoding of the $^{6}\text{Li}$ nuclear spin states ($I=1$) into two-qubit computational basis states.}
\label{tab:li6_nuclear_mapping}
\begin{tabular}{cc}
\toprule
Nuclear spin state ($m_I$) & Two-qubit state ($|q_2 q_1\rangle$) \\
\midrule
$+1$ & $|00\rangle$ \\
$0$ & $|01\rangle$ \\
$-1$ & $|10\rangle$ \\
Unphysical / Padding & $|11\rangle$ \\
\bottomrule
\end{tabular}
\end{table}

\begin{table}[htbp]
\centering
\caption{Complete 3-qubit state mapping for the $^{6}\text{Li}$ ground state Hilbert space ($I=1, J=1/2$).}
\label{tab:li6_combined_mapping}
\begin{tabular}{cccc}
\toprule
Nuclear spin ($m_I$) & Electron spin ($m_J$) & 3-Qubit state ($|q_2 q_1 q_0\rangle$) & Hilbert space status \\
\midrule
$+1$ & $+\frac{1}{2}$ & $|000\rangle$ & Physical \\
$+1$ & $-\frac{1}{2}$ & $|001\rangle$ & Physical \\
$0$  & $+\frac{1}{2}$ & $|010\rangle$ & Physical \\
$0$  & $-\frac{1}{2}$ & $|011\rangle$ & Physical \\
$-1$ & $+\frac{1}{2}$ & $|100\rangle$ & Physical \\
$-1$ & $-\frac{1}{2}$ & $|101\rangle$ & Physical \\
\text{Unphysical} & $+\frac{1}{2}$ & $|110\rangle$ & Unphysical / Padding \\
\text{Unphysical} & $-\frac{1}{2}$ & $|111\rangle$ & Unphysical / Padding \\
\bottomrule
\end{tabular}
\end{table}

Expressing the $I=1$ nuclear spin operators as linear combinations of two-qubit Pauli matrices via ladder operators yields:
\begin{align}
I_x &= \frac{1}{2\sqrt{2}} \left( I \otimes X + Z \otimes X + X \otimes X + Y \otimes Y \right), \\
I_y &= \frac{1}{2\sqrt{2}} \left( I \otimes Y + Z \otimes Y + Y \otimes X - X \otimes Y \right), \\
I_z &= \frac{1}{2} (Z \otimes I) + \frac{1}{2} (Z \otimes Z).
\end{align}

\begin{figure}[htbp]
\centering
\includegraphics[width=0.7\textwidth]{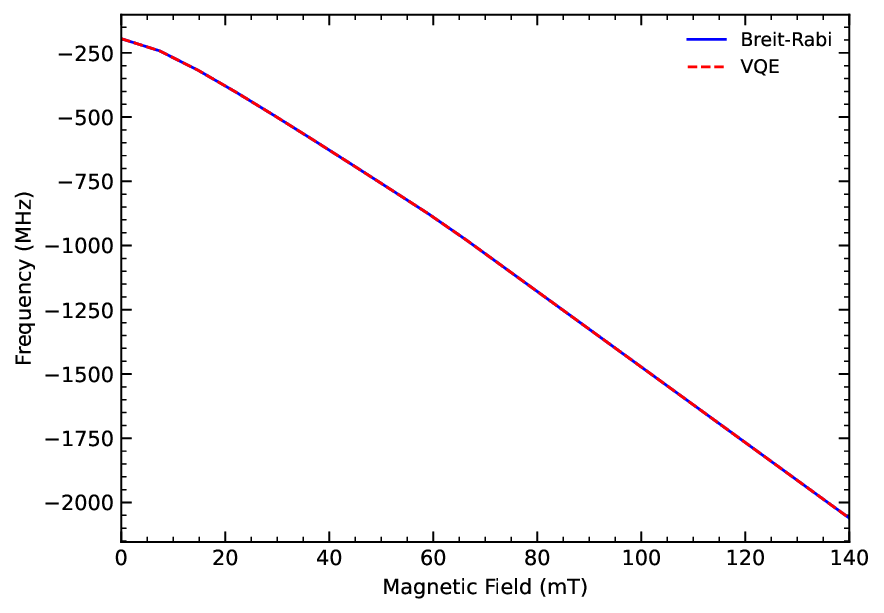}
\caption{Comparison between the exact Breit--Rabi ground-state energy and the energy obtained using the Variational Quantum Eigensolver (VQE) for $^{6}$Li.}
\label{fig:Li6roundTracking}
\end{figure}

Combining these with the electron spin operators gives the complete 3-qubit Pauli Hamiltonian for $^{6}\text{Li}$:
\begin{align}
H =&\; c_1 (IXX + ZXX + IYY + ZYY) \nonumber\\
& + c_2 (XXX + YXY + YYX - XYY) \nonumber\\
& + c_3 (ZIZ + ZZZ) + c_4 (IIZ) + c_5 (ZII) + c_6 (ZZI),
\label{eq:li6_qubit}
\end{align}
where the numerical coefficients are defined as:
\begin{align}
c_1 &= \frac{A_{\text{hfs}}}{4\sqrt{2}}, & c_2 &= \frac{A_{\text{hfs}}}{4}, & c_3 &= \frac{A_{\text{hfs}}}{4}, \\
c_4 &= \frac{g_J \mu_B B}{2}, & c_5 &= -\frac{g_I \mu_N B}{2}, & c_6 &= -\frac{g_I \mu_N B}{2}.
\end{align}

\subsection{Variational ansatz}

In the Variational Quantum Eigensolver (VQE), the unknown ground state of a quantum system is approximated by a parameterized trial state instead of being solved directly. This trial state is generated by a quantum circuit, known as the variational ansatz, whose adjustable parameters are optimized by a classical optimizer. Starting from the computational basis state, the ansatz prepares

\begin{equation}
|\psi(\boldsymbol{\theta})\rangle
=
U(\boldsymbol{\theta})|0\rangle^{\otimes n},
\end{equation}

where $U(\boldsymbol{\theta})$ denotes a parameterized unitary transformation acting on an $n$-qubit register and $\boldsymbol{\theta}$ represents the set of variational parameters. During each VQE iteration, the quantum processor prepares the trial state, evaluates the expectation value of the Hamiltonian, and the classical optimizer updates the parameters until the energy reaches its minimum. Consequently, the quality of the final solution depends strongly on the ability of the chosen ansatz to represent the true ground state.

\begin{figure}[htbp]
\centering
\begin{tikzpicture}[
    scale=0.95,
    gate/.style={draw, fill=blue!10, minimum size=8mm, rounded corners=2pt, font=\small},
    measure/.style={draw, fill=orange!15, minimum size=8mm, rounded corners=2pt, font=\small},
    opt/.style={draw, fill=green!15, minimum height=10mm, minimum width=38mm, rounded corners=4pt, font=\bfseries\small},
    wire/.style={thick},
    cwire/.style={thick, double, double distance=1pt},
    dot/.style={circle, fill=black, inner sep=2pt},
    target/.style={circle, draw, inner sep=2.5pt, path picture={
        \draw[line width=0.6pt] 
            (path picture bounding box.north) -- (path picture bounding box.south) 
            (path picture bounding box.west) -- (path picture bounding box.east);
    }},
    arrow/.style={-Stealth, thick, color=blue!70!black}
]

    \node (q0_label) at (0, 1.2) {$|0\rangle$};
    \node (q1_label) at (0, 0.0) {$|0\rangle$};

    \node[gate] (ry1) at (1.5, 1.2) {$R_y(\theta_0)$};
    \node[gate] (ry2) at (1.5, 0.0) {$R_y(\theta_1)$};

    \node[dot] (cnot1_ctrl) at (3.2, 1.2) {};
    \node[target] (cnot1_targ) at (3.2, 0.0) {};
    \draw[wire] (cnot1_ctrl) -- (cnot1_targ);

    \node[gate] (rz1) at (4.7, 1.2) {$R_z(\phi_2)$};
    \node[gate] (rz2) at (4.7, 0.0) {$R_z(\phi_3)$};

    \node[dot] (cnot2_ctrl) at (6.2, 1.2) {};
    \node[target] (cnot2_targ) at (6.2, 0.0) {};
    \draw[wire] (cnot2_ctrl) -- (cnot2_targ);

    \node[gate] (ry3) at (7.7, 1.2) {$R_y(\theta_4)$};
    \node[gate] (ry4) at (7.7, 0.0) {$R_y(\theta_5)$};

    \node[measure] (m0) at (9.3, 1.2) {$\mathcal{M}$};
    \node[measure] (m1) at (9.3, 0.0) {$\mathcal{M}$};

    \draw[wire] (q0_label) -- (ry1) -- (cnot1_ctrl) -- (rz1) -- (cnot2_ctrl) -- (ry3) -- (m0);
    \draw[wire] (q1_label) -- (ry2) -- (cnot1_targ) -- (rz2) -- (cnot2_targ) -- (ry4) -- (m1);

    \node[draw, fill=red!10, rounded corners=3pt, align=center, font=\small] (expH) at (11.2, 0.6) {Compute\\$\langle H \rangle$};
    \draw[cwire] (m0.east) -- ++(0.4,0) |- (expH.west);
    \draw[cwire] (m1.east) -- ++(0.4,0) |- (expH.west);

    \node[opt] (optimizer) at (5.3, -1.8) {Classical Optimizer};

    \draw[arrow] (expH.south) |- (optimizer.east) 
        node[midway, right, font=\scriptsize] {Energy $\langle H \rangle$};
    \draw[arrow] (optimizer.west) -| (-0.4, 0.6) -- (0.5, 0.6) 
        node[midway, above, font=\tiny, align=center] {Update $\boldsymbol{\theta}, \boldsymbol{\phi}$};

    \draw[decorate, decoration={brace, amplitude=4pt}] (0.9, 1.8) -- (2.1, 1.8) 
        node[midway, above=4pt, font=\tiny, align=center] {Individual\\Superposition};
    \draw[decorate, decoration={brace, amplitude=4pt}] (2.8, 1.8) -- (3.6, 1.8) 
        node[midway, above=4pt, font=\tiny, align=center] {Spin\\Correlation};
    \draw[decorate, decoration={brace, amplitude=4pt}] (4.1, 1.8) -- (5.3, 1.8) 
        node[midway, above=4pt, font=\tiny, align=center] {Relative\\Phase};
    \draw[decorate, decoration={brace, amplitude=4pt}] (5.8, 1.8) -- (6.6, 1.8) 
        node[midway, above=4pt, font=\tiny, align=center] {Phase\\Mixing};
    \draw[decorate, decoration={brace, amplitude=4pt}] (7.1, 1.8) -- (8.3, 1.8) 
        node[midway, above=4pt, font=\tiny, align=center] {Final\\Tuning};

\end{tikzpicture}
\caption{\small Two-qubit parameterized VQE ansatz and classical optimization loop.}
\label{fig:vqe_ansatz_circuit}
\end{figure}
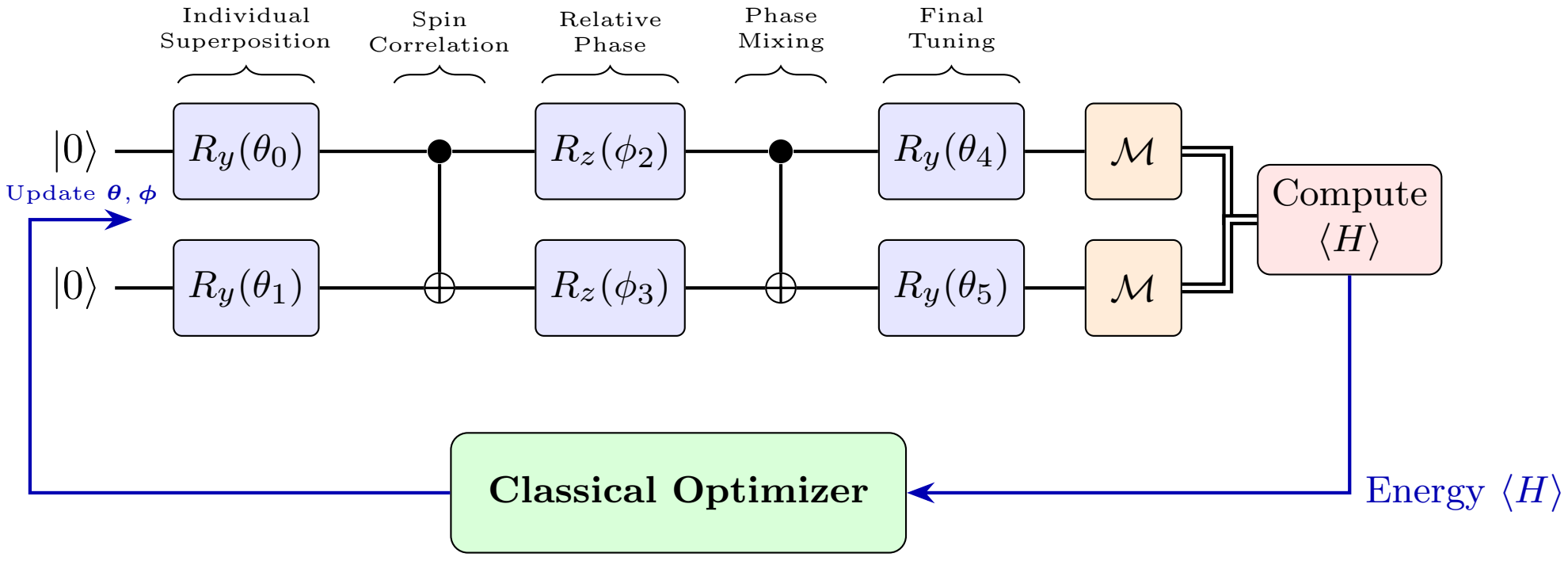

\begin{figure}[htbp]
\centering
\begin{tikzpicture}[
    scale=1.0,
    wire/.style={thick},
    ry_gate/.style={draw=blue!80!black, fill=blue!20, thick, rounded corners=2pt, minimum width=1.4cm, minimum height=0.75cm, font=\small},
    rz_gate/.style={draw=red!80!black, fill=red!20, thick, rounded corners=2pt, minimum width=1.4cm, minimum height=0.75cm, font=\small},
    ry_end_gate/.style={draw=orange!80!black, fill=orange!20, thick, rounded corners=2pt, minimum width=1.4cm, minimum height=0.75cm, font=\small},
    blue_box/.style={draw=blue!80!black, thick, dashed, rounded corners=6pt, inner sep=6pt},
    red_box/.style={draw=red!80!black, thick, dashed, rounded corners=6pt, inner sep=6pt},
    orange_box/.style={draw=orange!80!black, thick, dashed, rounded corners=6pt, inner sep=6pt},
    ctrl_blue/.style={circle, fill=blue!90!black, inner sep=2.2pt},
    target_blue/.style={circle, draw=blue!90!black, thick, minimum size=4.5mm, inner sep=0pt, path picture={
        \draw[line width=0.7pt, blue!90!black] 
            (path picture bounding box.north) -- (path picture bounding box.south) 
            (path picture bounding box.west) -- (path picture bounding box.east);
    }},
    ctrl_red/.style={circle, fill=red!80!black, inner sep=2.2pt},
    target_red/.style={circle, draw=red!80!black, thick, minimum size=4.5mm, inner sep=0pt, path picture={
        \draw[line width=0.8pt, red!80!black] 
            (path picture bounding box.north) -- (path picture bounding box.south) 
            (path picture bounding box.west) -- (path picture bounding box.east);
    }}
]

    \draw[wire] (-0.5, 1.0) -- (7.5, 1.0);
    \draw[wire] (-0.5, -0.2) -- (7.5, -0.2);

    \node[ry_gate] (ry0) at (0.8, 1.0) {$R_Y(\theta_0)$};
    \node[ry_gate] (ry1) at (0.8, -0.2) {$R_Y(\theta_1)$};

    \node[ctrl_blue] (c1_ctrl) at (2.2, 1.0) {};
    \node[target_blue] (c1_targ) at (2.2, -0.2) {};
    \draw[thick, blue!90!black] (c1_ctrl) -- (c1_targ);

    \node[rz_gate] (rz2) at (3.6, 1.0) {$R_Z(\phi_2)$};
    \node[rz_gate] (rz3) at (3.6, -0.2) {$R_Z(\phi_3)$};

    \node[target_red] (c2_targ) at (5.0, 1.0) {};
    \node[ctrl_red] (c2_ctrl) at (5.0, -0.2) {};
    \draw[thick, red!80!black] (c2_ctrl) -- (c2_targ);

    \node[ry_end_gate] (ry4) at (6.4, 1.0) {$R_Y(\theta_4)$};
    \node[ry_end_gate] (ry5) at (6.4, -0.2) {$R_Y(\theta_5)$};

\end{tikzpicture}

\caption{\small Parameterized two-qubit variational ansatz employed in the VQE algorithm. The circuit consists of an initial layer of single-qubit $R_Y$ rotations, followed by two entangling CNOT gates separated by single-qubit $R_Z$ rotations, and concludes with a final layer of $R_Y$ rotations. The six variational parameters, $\mathbf{p} = (\theta_0, \theta_1, \phi_2, \phi_3, \theta_4, \theta_5)$, are optimized by the classical optimizer to minimize the expectation value of the Hamiltonian.}
\label{fig:vqe_ansatz_image}
\end{figure}
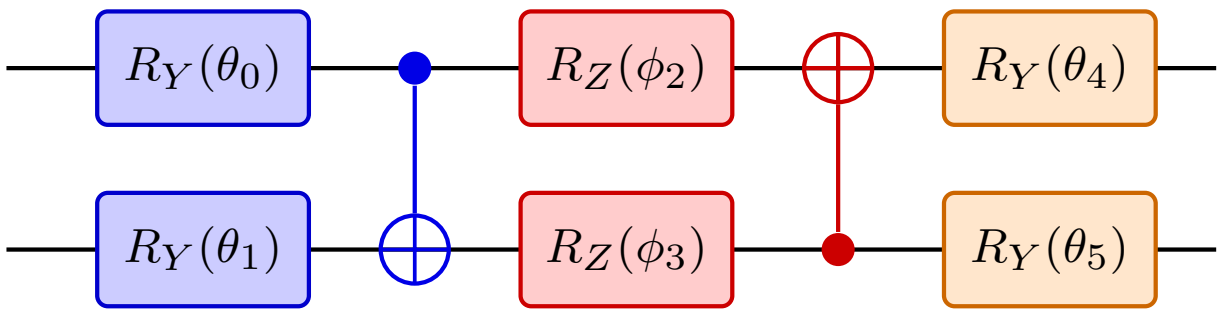

An effective ansatz should be expressive enough to approximate the ground state while remaining sufficiently shallow for efficient execution on present-day quantum hardware. Since the hydrogen hyperfine Hamiltonian contains both single-spin terms and interaction terms between the electron and proton spins, the ansatz must be capable of representing individual spin orientations as well as their quantum correlations. For this reason, the two-qubit hardware-efficient circuit shown in Fig.~\ref{fig:vqe_ansatz_image} was adopted for Hydrogen.

The circuit starts with independent $R_y$ rotations on both qubits,
\begin{equation}
R_y(\theta)=
\exp\left(-\frac{i\theta Y}{2}\right),
\end{equation}

which rotate each qubit away from the computational basis state and prepare a general superposition. At this stage, the electron and proton spins can be adjusted independently through the variational parameters, allowing the optimizer to explore different spin configurations.

The first CNOT gate \cite{nielsen_chuang_2010} then introduces entanglement between the two qubits. This step is particularly important because the hyperfine interaction couples the electron and proton spins. If only single-qubit rotations were used, the trial state would remain a product state and would not be able to reproduce the correlated nature of the physical ground state.

Following the entangling operation, single-qubit rotations about the $z$-axis,

\begin{equation}
R_z(\phi)=
\exp\left(-\frac{i\phi Z}{2}\right),
\end{equation}

modify the relative phases of the quantum amplitudes without changing their probabilities. Although these phase rotations do not alter the measurement outcomes directly, they influence the interference between basis states and therefore affect the expectation values of the interaction terms in the Hamiltonian. The second CNOT gate further combines the amplitude and phase information, producing a richer set of entangled states than would be obtained from a single entangling layer. Finally, the last pair of $R_y$ rotations fine-tunes the amplitudes of the trial state before the energy is evaluated.

The complete ansatz contains six variational parameters,
\[
\boldsymbol{\theta}
=
(\theta_0,\theta_1,\phi_2,\phi_3,\theta_4,\theta_5),
\]

and follows the sequence

\[
R_y
\rightarrow
\mathrm{CNOT}
\rightarrow
R_z
\rightarrow
\mathrm{CNOT}
\rightarrow
R_y.
\]

This combination of local rotations and entangling operations provides sufficient flexibility to describe the electron--proton spin correlations while keeping the circuit depth relatively small.
\begin{figure}[htbp]
\centering
\begin{tikzpicture}[
    scale=0.92,
    wire/.style={thick},
    ry_blue/.style={draw=blue!80!black, fill=blue!20, thick, rounded corners=2pt, minimum width=1.35cm, minimum height=0.75cm, font=\small},
    ry_red/.style={draw=red!80!black, fill=red!20, thick, rounded corners=2pt, minimum width=1.35cm, minimum height=0.75cm, font=\small},
    ry_green/.style={draw=green!60!black, fill=green!20, thick, rounded corners=2pt, minimum width=1.35cm, minimum height=0.75cm, font=\small},
    blue_box/.style={draw=blue!80!black, thick, dashed, rounded corners=6pt, inner sep=6pt},
    green_box/.style={draw=green!60!black, thick, dashed, rounded corners=6pt, inner sep=6pt},
    red_box/.style={draw=red!80!black, thick, dashed, rounded corners=6pt, inner sep=6pt},
    ctrl/.style={circle, fill=black, inner sep=2pt},
    targ/.style={circle, draw=black, thick, minimum size=4.5mm, inner sep=0pt, path picture={
        \draw[line width=0.8pt, black] 
            (path picture bounding box.north) -- (path picture bounding box.south) 
            (path picture bounding box.west) -- (path picture bounding box.east);
    }}
]

    \node at (-1.0, 1.2) {$|0\rangle$};
    \node at (-1.0, 0.0) {$|0\rangle$};
    \node at (-1.0, -1.2) {$|0\rangle$};

    \draw[wire] (-0.7, 1.2) -- (9.2, 1.2);
    \draw[wire] (-0.7, 0.0) -- (9.2, 0.0);
    \draw[wire] (-0.7, -1.2) -- (9.2, -1.2);

    \node[ry_blue] (ry0) at (0.5, 1.2) {$R_Y(\theta_0)$};
    \node[ry_blue] (ry1) at (0.5, 0.0) {$R_Y(\theta_1)$};
    \node[ry_blue] (ry2) at (0.5, -1.2) {$R_Y(\theta_2)$};

    \node[ctrl] (c1_ctrl) at (1.75, 1.2) {};
    \node[targ] (c1_targ) at (1.75, 0.0) {};
    \draw[thick] (c1_ctrl) -- (c1_targ);

    \node[ctrl] (c2_ctrl) at (2.45, 1.2) {};
    \node[targ] (c2_targ) at (2.45, -1.2) {};
    \draw[thick] (c2_ctrl) -- (c2_targ);

    \node[ctrl] (c3_ctrl) at (3.15, 0.0) {};
    \node[targ] (c3_targ) at (3.15, -1.2) {};
    \draw[thick] (c3_ctrl) -- (c3_targ);

    \node[ry_red] (ry3) at (4.4, 1.2) {$R_Y(\theta_3)$};
    \node[ry_red] (ry4) at (4.4, 0.0) {$R_Y(\theta_4)$};
    \node[ry_red] (ry5) at (4.4, -1.2) {$R_Y(\theta_5)$};

    \node[ctrl] (c4_ctrl) at (5.65, 1.2) {};
    \node[targ] (c4_targ) at (5.65, 0.0) {};
    \draw[thick] (c4_ctrl) -- (c4_targ);

    \node[ctrl] (c5_ctrl) at (6.35, 1.2) {};
    \node[targ] (c5_targ) at (6.35, -1.2) {};
    \draw[thick] (c5_ctrl) -- (c5_targ);

    \node[ctrl] (c6_ctrl) at (7.05, 0.0) {};
    \node[targ] (c6_targ) at (7.05, -1.2) {};
    \draw[thick] (c6_ctrl) -- (c6_targ);

    \node[ry_green] (ry6) at (8.3, 1.2) {$R_Y(\theta_6)$};
    \node[ry_green] (ry7) at (8.3, 0.0) {$R_Y(\theta_7)$};
    \node[ry_green] (ry8) at (8.3, -1.2) {$R_Y(\theta_8)$};

\end{tikzpicture}
\caption{\small Three-qubit \textit{RealAmplitudes} variational ansatz ($\text{reps}=2$). The circuit consists of three layers of parameterized single-qubit $R_Y$ rotations interleaved with two full-entanglement CNOT layers. The variational parameter vector $\mathbf{p} = (\theta_0, \theta_1, \theta_2, \theta_3, \theta_4, \theta_5, \theta_6, \theta_7, \theta_8)$ is optimized by the classical optimizer to minimize the expectation value of the Hamiltonian.}
\label{fig:real_amplitudes_3qubit_reps2}
\end{figure}
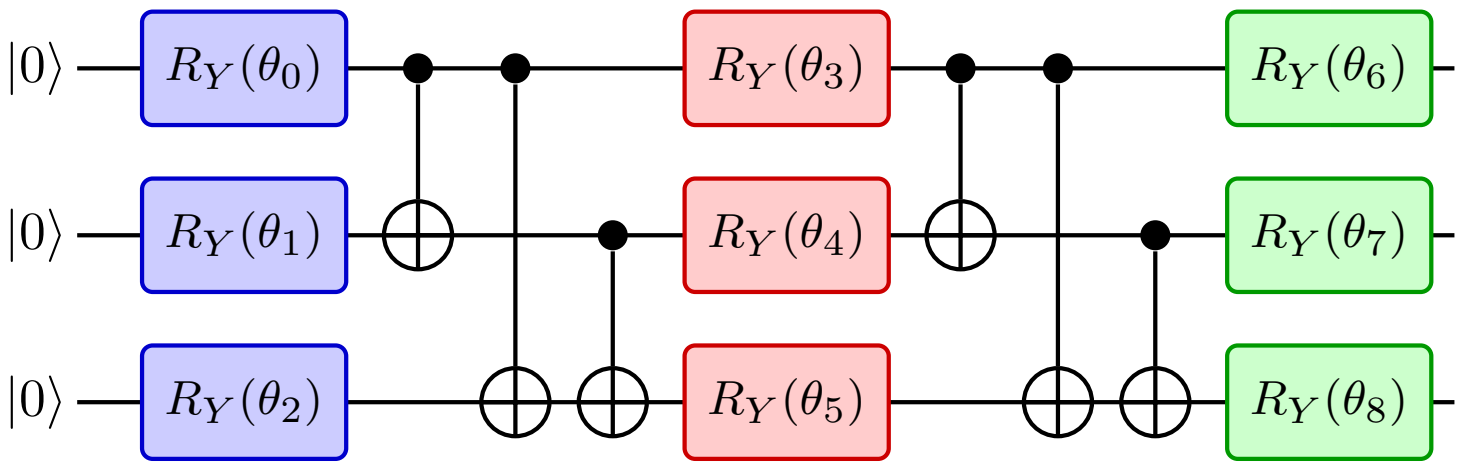

A different strategy was adopted for the $^{87}$Rb system because its Hamiltonian was mapped onto three qubits. Rather than constructing a custom circuit, the built-in \texttt{RealAmplitudes} ansatz available in Qiskit was employed. As illustrated in Fig.~\ref{fig:real_amplitudes_3qubit_reps2}, the circuit is composed of alternating layers of parameterized $R_y$ rotations and CNOT gates arranged with full entanglement.

The first rotation layer prepares each qubit in an adjustable superposition, after which every qubit is entangled with the others through a full-entanglement CNOT layer. A second set of $R_y$ rotations further refines the trial state, and the final entangling layer increases the range of quantum correlations that the circuit can represent. In this work, two repetitions (\texttt{reps}=2) were used, which provided a good compromise between expressibility and circuit depth, yielding $N_{\text{params}} = n(r + 1)$ variational parameters and $N_{\text{CNOT}} = r \cdot \frac{n(n - 1)}{2}$ CNOT gates for full entanglement across $n$ qubits and $r$ repetitions. This choice was found to be sufficient for accurately approximating the ground-state energy of the mapped three-qubit Hamiltonian without introducing unnecessary circuit complexity. The same ansatz was also used for all other alkali-metal isotopes considered in this work, except $^{6}$Li.

In a similar manner, a hardware-efficient layered three-qubit variational ansatz is used for the ${}^{6}\mathrm{Li}$ system. The ansatz circuit consists of five stages: an initial $R_y$ rotation layer, a first entangling layer using CNOT gates, an $R_z$ rotation layer, a second reverse-entangling layer, and a final $R_y$ rotation layer. The ansatz contains three qubits and nine variational parameters, comprising six single-qubit $R_y$ rotation gates, three $R_z$ rotation gates, and four CNOT gates.

The overall structure of the ansatz is

\begin{equation}
R_y \longrightarrow \mathrm{CNOT} \longrightarrow R_z
\longrightarrow \mathrm{CNOT} \longrightarrow R_y,
\end{equation}

which forms a hardware-efficient layered variational ansatz. The $R_y$ gates control the amplitudes, while the $R_z$ gates control
the phases of the quantum state. The two CNOT layers create and spread
correlations between the qubits. The first CNOT layer creates correlations
in one direction, while the second reverse CNOT layer spreads these
correlations in the opposite direction. Together, these gates make the
circuit flexible enough to approximate the ground state of the
$^{6}\mathrm{Li}$ Hamiltonian as the magnetic field changes.

According to the variational principle (\ref{eq:variational}), $E_0$ is the exact ground-state energy. Therefore, the optimization procedure seeks the parameter set that minimizes the expectation value of the Hamiltonian, yielding the best approximation to the ground state that can be represented by the chosen ansatz.

\subsection{Classical optimizer}

After preparing the trial quantum state, the expectation value of the Hamiltonian is evaluated on the quantum circuit. This energy is supplied to a classical optimization algorithm, which updates the variational parameters to minimize the energy.

The optimization problem can be expressed as

\begin{equation}
\boldsymbol{\theta}^{*}
=
\arg\min_{\boldsymbol{\theta}}
\langle
\psi(\boldsymbol{\theta})
|
H
|
\psi(\boldsymbol{\theta})
\rangle.
\end{equation}

The optimization is performed iteratively. During each iteration, the quantum circuit prepares the trial state and evaluates the energy expectation value, while the classical optimizer determines a new set of circuit parameters. This hybrid quantum--classical loop continues until convergence is achieved.

In the present work, different classical optimization algorithms were employed depending on the atomic system and variational circuit configuration. For hydrogen, the  Broyden-Fletcher-Goldfarb-Shanno algorithm (BFGS) was used. The same optimizer was also employed for the $^{6}\text{Li}$. BFGS is a gradient-based method that leverages analytical or parameter-shift gradient evaluations to update variational parameters efficiently, ensuring rapid and precise convergence in lower-dimensional or smoother parameter landscapes. Conversely, for the heavier alkali-metal systems ($^{7}\text{Li}$, $^{23}\text{Na}$, $^{39}\text{K}$, and $^{87}\text{Rb}$), the Constrained Optimization BY Linear Approximation (COBYLA) algorithm was primarily employed. As a derivative-free optimizer that constructs local linear approximations, COBYLA remains effective across the rugged cost landscapes of multi-qubit parametrizations in larger atomic spaces, where gradient evaluations can become numerically unstable. The choice of optimizer was thus tailored to balance convergence speed, parameter-space dimensionality, and resilience to noise across the respective variational calculations. The optimized parameter set $\boldsymbol{\theta}^{*}$ corresponds to the minimum energy obtained using the selected ansatz and provides an approximation to the ground-state wavefunction. The resulting energy is then compared with the corresponding Breit--Rabi energy to evaluate the accuracy of the VQE algorithm.

For the hydrogen atom, the VQE ground-state energies are compared with the corresponding Breit--Rabi energies over a range of external magnetic fields, as presented in Table~\ref{tab:HydrogenResults}. The comparison between the VQE and Breit--Rabi ground-state energies is also illustrated graphically in Fig.~\ref{fig:HGroundTracking}. Similarly, for the investigated alkali atoms, the VQE ground-state energies are compared with the corresponding Breit--Rabi energies. The detailed numerical results for $^{87}\text{Rb}$ are summarized in Table~\ref{tab:RbResults}, while the VQE energy tracking curves for $^{7}\text{Li}$, $^{23}\text{Na}$, $^{39}\text{K}$, and $^{87}\text{Rb}$ across varying magnetic fields are illustrated in Fig.~\ref{fig:alkali_ground}, with the corresponding plot for $^{6}\text{Li}$ shown in Fig.~\ref{fig:Li6roundTracking}. The reference ground-state energies are obtained through exact classical diagonalization and analytical Breit–Rabi calculations. The VQE estimates show close agreement with these reference values. The tiny discrepancies emphasize the quality of the installed multi-qubit Hamiltonians mapping, variational ansatzes, and classical optimizations to yield the pertinent quantum-mechanical answers.

\begin{table}[htbp]
\caption{Comparison of the ground-state energies obtained using the Variational Quantum Eigensolver (VQE) and the Breit--Rabi (BR) formula for hydrogen at different magnetic fields.}
\label{tab:HydrogenResults}

\begin{tabular}{cccc}
\toprule
$B$ (mT) &
Exact (MHz) &
VQE (MHz) &
Error (MHz) \\
\midrule
0.00  & -1065.304 & -1065.304 & 0.00000 \\
1.05  & -1065.458 & -1065.457 & 0.00093 \\
2.11  & -1065.919 & -1065.915 & 0.00372 \\
3.16  & -1066.686 & -1066.677 & 0.00836 \\
4.21  & -1067.758 & -1067.743 & 0.01484 \\
5.26  & -1069.135 & -1069.112 & 0.02314 \\
6.32  & -1070.814 & -1070.781 & 0.03325 \\
7.37  & -1072.793 & -1072.748 & 0.04514 \\
8.42  & -1075.070 & -1075.011 & 0.05877 \\
9.47  & -1077.642 & -1077.567 & 0.07411 \\
10.53 & -1080.505 & -1080.414 & 0.09114 \\
11.58 & -1083.657 & -1083.547 & 0.10980 \\
12.63 & -1087.093 & -1086.963 & 0.13010 \\
13.68 & -1090.811 & -1090.659 & 0.15190 \\
14.74 & -1094.804 & -1094.629 & 0.17520 \\
15.79 & -1099.069 & -1098.869 & 0.20000 \\
16.84 & -1103.602 & -1103.376 & 0.22610 \\
17.89 & -1108.397 & -1108.144 & 0.25370 \\
18.95 & -1113.450 & -1113.167 & 0.28250 \\
20.00 & -1118.755 & -1118.442 & 0.31260 \\
\bottomrule
\end{tabular}

\end{table}
\begin{table}[htbp]
\centering
\caption{Comparison of the ground-state energies obtained using the Variational Quantum Eigensolver (VQE) and the exact solution for the $^{87}$Rb atom at different magnetic fields.}
\label{tab:RbResults}
\begin{tabular}{cccc}
\toprule
$B$ (mT) & Exact (MHz) & VQE (MHz) & Error (MHz) \\
\midrule
0.00     & -4271.676632 & -4271.676630 & $1.469\times10^{-6}$ \\
78.95    & -4938.413953 & -4938.413366 & $5.874\times10^{-4}$ \\
157.89   & -5766.218152 & -5766.217747 & $4.048\times10^{-4}$ \\
236.84   & -6686.908164 & -6686.907987 & $1.775\times10^{-4}$ \\
315.79   & -7662.906208 & -7662.905995 & $2.125\times10^{-4}$ \\
394.74   & -8673.528863 & -8673.528342 & $5.218\times10^{-4}$ \\
473.68   & -9706.925700 & -9706.924985 & $7.155\times10^{-4}$ \\
552.63   & -10755.968713 & -10755.968419 & $2.939\times10^{-4}$ \\
631.58   & -11816.166825 & -11816.166689 & $1.353\times10^{-4}$ \\
710.53   & -12884.571174 & -12884.570280 & $8.936\times10^{-4}$ \\
789.47   & -13959.174813 & -13959.173028 & $1.785\times10^{-3}$ \\
868.42   & -15038.568829 & -15038.566837 & $1.992\times10^{-3}$ \\
947.37   & -16121.737229 & -16121.736307 & $9.221\times10^{-4}$ \\
1026.32  & -17207.930048 & -17207.929517 & $5.313\times10^{-4}$ \\
1105.26  & -18296.582271 & -18296.580746 & $1.525\times10^{-3}$ \\
1184.21  & -19387.260496 & -19387.258337 & $2.159\times10^{-3}$ \\
1263.16  & -20479.626939 & -20479.625258 & $1.681\times10^{-3}$ \\
1342.11  & -21573.414580 & -21573.413788 & $7.913\times10^{-4}$ \\
1421.05  & -22668.409637 & -22668.405426 & $4.211\times10^{-3}$ \\
1500.00  & -23764.438985 & -23764.437986 & $9.986\times10^{-4}$ \\
\bottomrule
\end{tabular}
\end{table}
\begin{table}[htbp]
\centering
\caption{Comparison of VQE and exact ground-state energies of ${}^{6}\mathrm{Li}$ in the magnetic field range of 0--140~mT.}
\label{tab:vqe_li6_no_penalty}

\begin{tabular}{rrrr}
\toprule
$B$ (mT) & VQE (MHz) & Exact (MHz) & Error (MHz) \\
\midrule
0.00   & -194.853276 & -194.853276 & $1.990\times10^{-13}$ \\
7.37   & -242.181358 & -242.181358 & $1.705\times10^{-13}$ \\
14.74  & -317.326382 & -317.326382 & $5.684\times10^{-13}$ \\
22.11  & -403.515258 & -403.515258 & $1.137\times10^{-13}$ \\
29.47  & -494.534916 & -494.534916 & $5.116\times10^{-13}$ \\
36.84  & -587.992039 & -587.992039 & $4.547\times10^{-13}$ \\
44.21  & -682.827627 & -682.827627 & $3.411\times10^{-13}$ \\
51.58  & -778.512237 & -778.512237 & $1.023\times10^{-12}$ \\
58.95  & -874.754645 & -874.754645 & $3.411\times10^{-13}$ \\
66.32  & -977.723657 & -977.723657 & $4.775\times10^{-12}$ \\
73.68  & -1085.913994 & -1085.913994 & $2.274\times10^{-12}$ \\
81.05  & -1194.144680 & -1194.144680 & $2.274\times10^{-12}$ \\
88.42  & -1302.405340 & -1302.405340 & $2.501\times10^{-12}$ \\
95.79  & -1410.688872 & -1410.688872 & $1.137\times10^{-12}$ \\
103.16 & -1518.990254 & -1518.990254 & $2.728\times10^{-12}$ \\
110.53 & -1627.305832 & -1627.305832 & $1.819\times10^{-12}$ \\
117.89 & -1735.632887 & -1735.632887 & $2.728\times10^{-12}$ \\
125.26 & -1843.969350 & -1843.969350 & $1.592\times10^{-12}$ \\
132.63 & -1952.313623 & -1952.313623 & $2.274\times10^{-12}$ \\
140.00 & -2060.664450 & -2060.664450 & $2.728\times10^{-12}$ \\
\bottomrule
\end{tabular}
\end{table}
\section{Noise analysis}\label{Sec4}

Although the Variational Quantum Eigensolver (VQE) accurately reproduces the ground-state energy of the hydrogen and rubidium atom under ideal conditions, practical quantum hardware is affected by decoherence and relaxation processes that reduce computational accuracy. In all simulations reported here, Hamiltonian expectation values and state fidelities are computed analytically from the statevector or evolved density matrix in the infinite-shot limit, meaning that finite-shot measurement sampling noise is not included alongside the gate-level $T_{1}$ and $T_{2}$ channels.
\subsection{Hydrogen atom}

To evaluate the robustness of the proposed two-qubit Hamiltonian against realistic hardware imperfections, gate-level noise simulations were performed by applying energy-relaxation ($T_1$) and dephasing ($T_2$) noise channels after each single and two-qubit gate.
The magnetic field was varied from $0$ to $20$ mT across $20$ evenly spaced points, while the coherence times were chosen as $T_1, T_2 \in \{2.5, 5, 10, 20, 50\}~\mu\mathrm{s}$ ($2500$--$50000~\mathrm{ns}$), covering typical operating timescales of superconducting quantum processors.

Across both noise models, the hyperfine and Zeeman Hamiltonian of the hydrogen atom is scaled in units of the hyperfine constant $A$ and mapped onto two qubits, with energies evaluated in units of frequency ($\mathrm{MHz}$). At each magnetic field value, variational ground-state preparation uses a six-parameter two-qubit ansatz built from single-qubit $\mathrm{RY}$ and $\mathrm{RZ}$ rotations together with two-qubit $\mathrm{CNOT}$ gates ($8$ gates total, circuit depth $d = 5$ for non-zero parameters), optimized using \texttt{BFGS} (with multi-start initialization at $B = 0$ and warm-starting along the field sweep) and benchmarked against both the noise-free VQE result and the exact Breit--Rabi ground-state solution. Rather than applying a single post-circuit channel, the noise channel is applied per qubit after each single-qubit gate (duration $\tau_{1\mathrm{q}} = 50~\mathrm{ns}$) and each two-qubit gate (duration $\tau_{2\mathrm{q}} = 300~\mathrm{ns}$), with state fidelity evaluated against the corresponding ideal variational statevector and physical density-matrix normalization enforced prior to computing expectation values and fidelities.
\subsubsection{$T_1$ Relaxation noise}

Energy relaxation, characterized by the time constant $T_1$, represents the spontaneous decay of an excited qubit state ($|1\rangle$) to the ground state ($|0\rangle$) due to energy exchange with the surrounding environment. Because Variational Quantum Eigensolver (VQE) circuits prepare parameterized states through sequential gate operations, relaxation reduces the population of the target variational state and shifts the measured Hamiltonian expectation value away from the ideal ground state. Amplitude damping is modeled using Kraus operators
\begin{equation}
K_0 = \begin{pmatrix} 1 & 0 \\ 0 & \sqrt{1 - \gamma} \end{pmatrix}, \qquad
K_1 = \begin{pmatrix} 0 & \sqrt{\gamma} \\ 0 & 0 \end{pmatrix},
\end{equation}
applied per qubit after each gate of duration $\tau_g \in \{\tau_{1\mathrm{q}}, \tau_{2\mathrm{q}}\}$ with damping probability $\gamma = 1 - \exp(-\tau_g/T_1)$.

\begin{figure}[htbp]
\centering
\begin{minipage}[t]{0.48\textwidth}
\centering
\includegraphics[width=\textwidth]{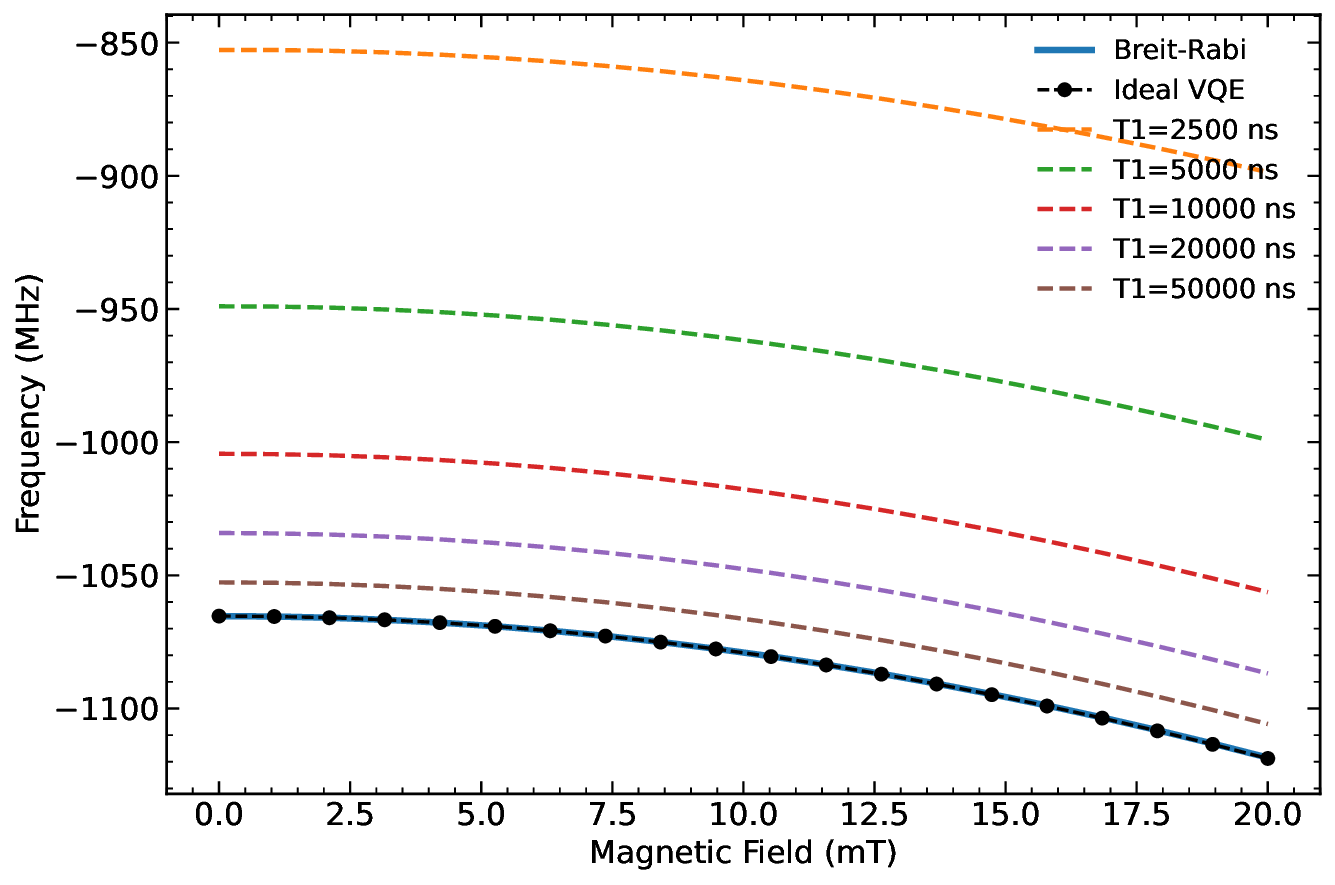}
\caption{Ground-state energy obtained using VQE in the presence of $T_1$ relaxation noise for different relaxation times. Longer relaxation times produce energies closer to the ideal VQE and exact Breit--Rabi results.}
\label{fig:T1Energy}
\end{minipage}
\hfill
\begin{minipage}[t]{0.48\textwidth}
\centering
\includegraphics[width=\textwidth]{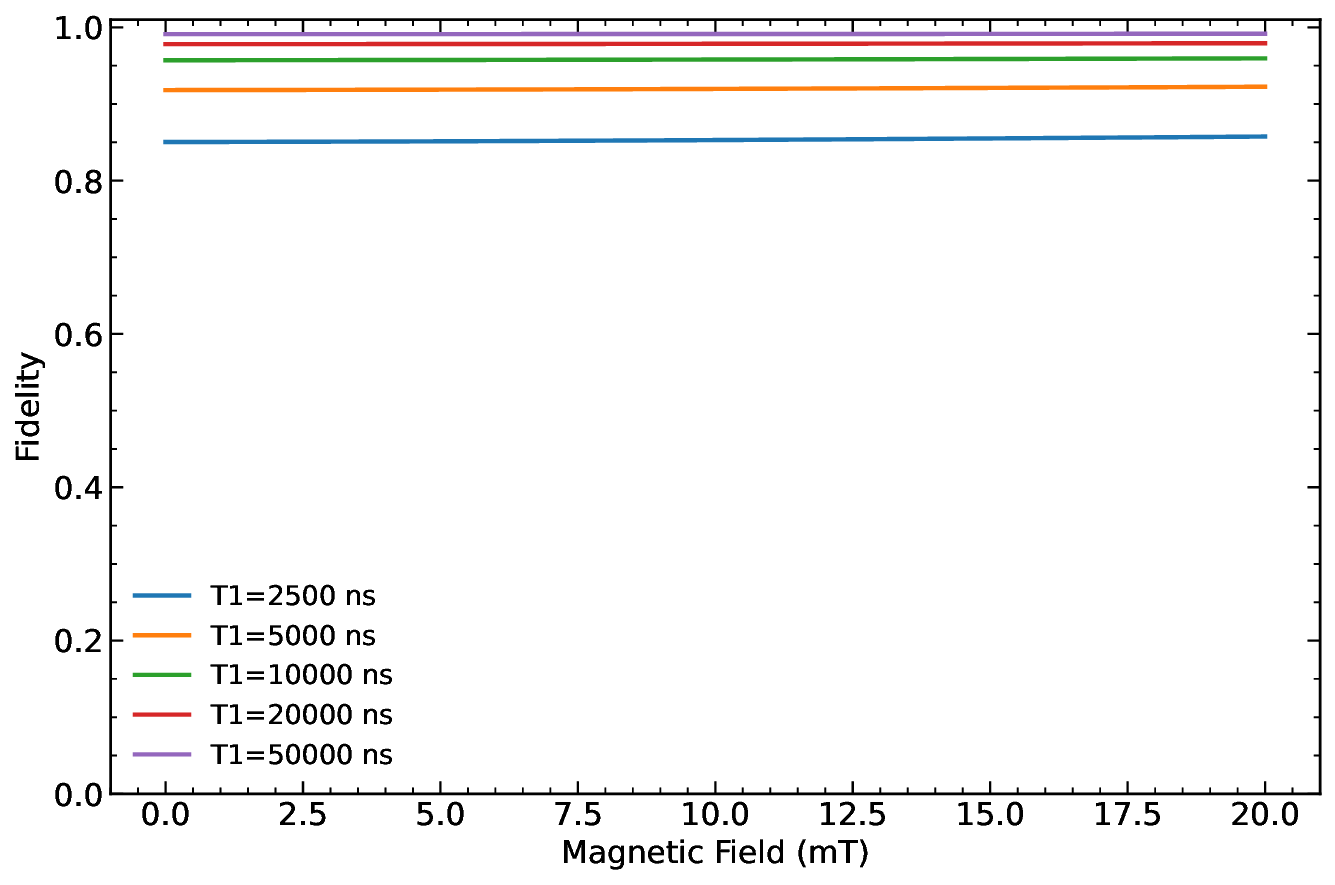}
\caption{State fidelity of the VQE ground state under $T_1$ relaxation noise as a function of magnetic field. Fidelity increases monotonically with increasing relaxation time and approaches unity for long-lived qubits.}
\label{fig:T1Fidelity}
\end{minipage}
\end{figure}

Figure~\ref{fig:T1Energy} shows the VQE ground-state energy under gate-level $T_1$ relaxation noise for $T_1 \in \{2.5, 5, 10, 20, 50\}~\mu\mathrm{s}$ ($2500$--$50000~\mathrm{ns}$). The solid curve denotes the exact Breit--Rabi solution, and the dashed black markers indicate the ideal VQE result.

 Across the $0$--$20$~mT sweep, the ideal VQE energy closely tracks the exact Breit--Rabi ground-state curve from approximately $-1065$~MHz at $0$~mT to around $-1120$~MHz at $20$~mT. Physically, hardware $T_1$ amplitude damping drives individual qubits toward the computational ground state $\vert 00\rangle$. Under our spin-to-qubit mapping, however, $\vert 00\rangle = \vert \uparrow_e \uparrow_p\rangle$ corresponds to the stretched atomic state $\vert F=1, m_F=+1\rangle$, which is the highest-energy level of the hyperfine manifold rather than the atomic ground state. Consequently, qubit relaxation ($\vert 1\rangle \to \vert 0\rangle$) transfers population out of the entangled singlet-like ground state ($\vert 01\rangle, \vert 10\rangle$) into higher-energy atomic states, producing pronounced upward frequency shifts for shorter $T_1$ values (e.g., starting near $-851$~MHz at $0$~mT for $T_1 = 2500$~ns and near $-950$~MHz for $T_1 = 5000$~ns).
 Increasing $T_1$ through $10000~\mathrm{ns}$ and $20000~\mathrm{ns}$ up to $50000~\mathrm{ns}$ progressively reduces $\gamma$ and brings the noisy VQE energy closer to the ideal and Breit--Rabi curves.

The corresponding state fidelities are shown in Fig.~\ref{fig:T1Fidelity}, increasing monotonically with $T_1$ across the magnetic-field range. At $T_1 = 2500~\mathrm{ns}$, the fidelity is around $0.85$, rising to roughly $0.92$ at $5000~\mathrm{ns}$, $0.96$ at $10000~\mathrm{ns}$, $0.98$ at $20000~\mathrm{ns}$, and approaching $\approx 0.99$ at $50000~\mathrm{ns}$, with only a slight variation across $0$--$20~\mathrm{mT}$.
\subsubsection{$T_2$ Dephasing noise}

The second dominant decoherence mechanism is phase damping, described by the coherence time $T_2$. Unlike relaxation, dephasing does not transfer energy between the qubit and its environment. Instead, it destroys the relative phase between quantum basis states, reducing quantum interference while leaving the populations unchanged. Phase damping is modeled using Kraus operators
\begin{equation}
K_0 = \sqrt{1 - \frac{\lambda}{2}}\,I, \qquad
K_1 = \sqrt{\frac{\lambda}{2}}\,\sigma_z = \sqrt{\frac{\lambda}{2}}\begin{pmatrix} 1 & 0 \\ 0 & -1 \end{pmatrix},
\end{equation}
applied per qubit after each gate of duration $\tau_g \in \{\tau_{1\mathrm{q}}, \tau_{2\mathrm{q}}\}$ with dephasing parameter $\lambda = 1 - \exp(-\tau_g/T_2)$.

\begin{figure}[htbp]
\centering
\begin{minipage}[t]{0.48\textwidth}
\centering
\includegraphics[width=\textwidth]{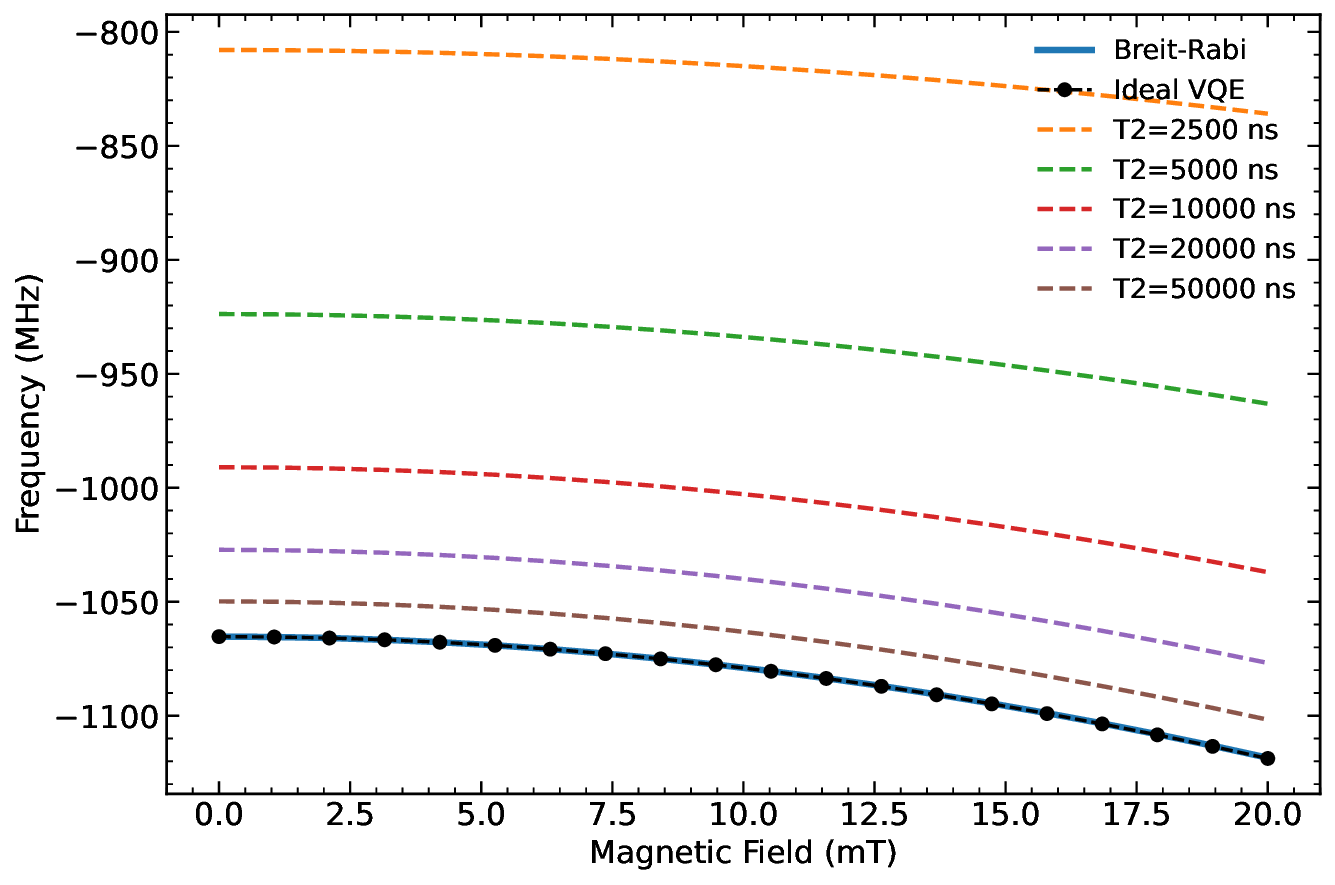}
\caption{Ground-state energy obtained using VQE under different $T_2$ dephasing times. Increasing the coherence time improves agreement with the ideal VQE and exact Breit--Rabi solution.}
\label{fig:T2Energy}
\end{minipage}
\hfill
\begin{minipage}[t]{0.48\textwidth}
\centering
\includegraphics[width=\textwidth]{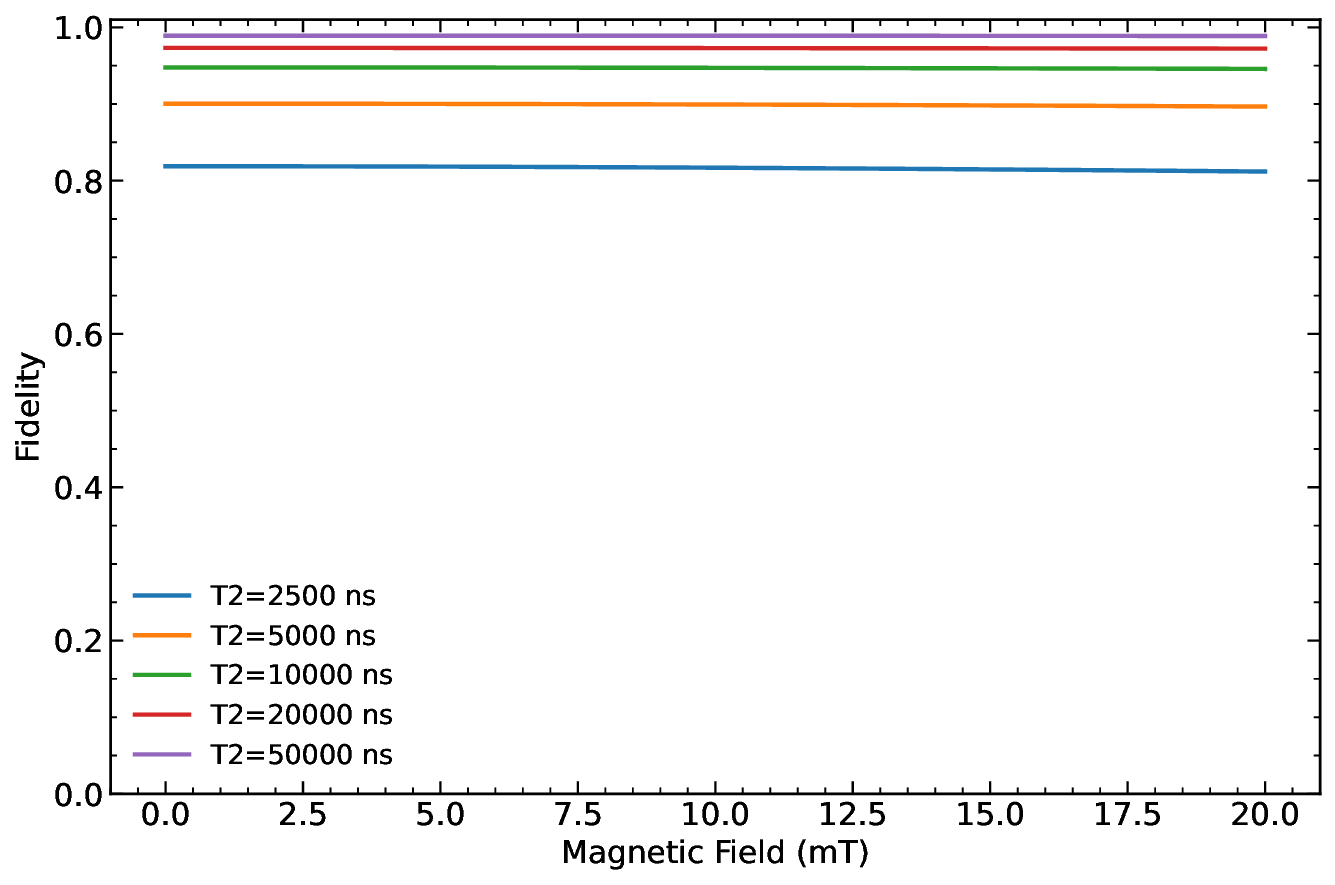}
\caption{Ground-state fidelity under $T_2$ dephasing noise for different coherence times. Fidelity improves steadily with increasing $T_2$ and approaches unity for long coherence times.}
\label{fig:T2Fidelity}
\end{minipage}
\end{figure}

Figure~\ref{fig:T2Energy} presents the VQE ground-state energy in the presence of gate-level dephasing noise for $T_2 \in \{2.5, 5, 10, 20, 50\}~\mu\mathrm{s}$ ($2500$--$50000~\mathrm{ns}$). The solid curve denotes the exact Breit--Rabi solution, and the dashed black markers indicate the ideal VQE result.

The behaviour is qualitatively similar to that observed for relaxation. For short coherence times, the estimated frequency shifts noticeably upward from the exact Breit--Rabi and ideal VQE curves (starting near $-806~\mathrm{MHz}$ at $0~\mathrm{mT}$ for $T_2 = 2500~\mathrm{ns}$ and near $-924~\mathrm{MHz}$ for $T_2 = 5000~\mathrm{ns}$) as decay of off-diagonal density-matrix coherence perturbs the expectation value. Increasing $T_2$ across $10000~\mathrm{ns}$, $20000~\mathrm{ns}$, and $50000~\mathrm{ns}$ reduces $\lambda$ and brings the VQE energy progressively closer to the ideal and Breit--Rabi reference.

The corresponding state fidelities are shown separately in Fig.~\ref{fig:T2Fidelity}, starting around $0.82$ for $T_2 = 2500~\mathrm{ns}$ and increasing steadily with $T_2$ to roughly $0.90$ ($5000~\mathrm{ns}$), $0.95$ ($10000~\mathrm{ns}$), $0.98$ ($20000~\mathrm{ns}$), and $\approx 0.99$ ($50000~\mathrm{ns}$) with weak dependence on the magnetic field.

\subsection{Rubidium-87}

The $^{87}$Rb hyperfine Hamiltonian requires a three-qubit representation owing to its nuclear spin $I=\frac{3}{2}$ and electronic spin $J=\frac{1}{2}$. Mapped onto three qubits and evaluated in $\mathrm{GHz}$ ($\mathrm{Energy}/h$), the corresponding VQE circuit uses a \texttt{RealAmplitudes} ansatz (\texttt{num\_qubits=3}, \texttt{reps=2}, full entanglement; $15$ decomposed gates and circuit depth $d = 9$) optimized with \texttt{COBYLA} using multi-start initialization at zero field and warm-starting along the sweep. Because it contains more qubits, parameterized rotations, and entangling gates than the hydrogen circuit, cumulative decoherence across sequential gates increases susceptibility to energy relaxation ($T_1$) and dephasing ($T_2$). To evaluate the robustness of the proposed three-qubit implementation, gate-level noise simulations were performed across $20$ evenly spaced magnetic-field points from $0$ to $1500~\mathrm{mT}$  by applying per-qubit Kraus channels after every single-qubit gate ($\tau_{1\mathrm{q}} = 50~\mathrm{ns}$) and two-qubit gate ($\tau_{2\mathrm{q}} = 300~\mathrm{ns}$) across all three qubits for coherence times $T_1, T_2 \in \{2.5, 5, 10, 20, 50\}~\mu\mathrm{s}$ ($2500$--$50000~\mathrm{ns}$).

\subsubsection{$T_1$ Relaxation noise}

\begin{figure}[htbp]
\centering
\begin{minipage}[t]{0.48\textwidth}
\centering
\includegraphics[width=\textwidth]{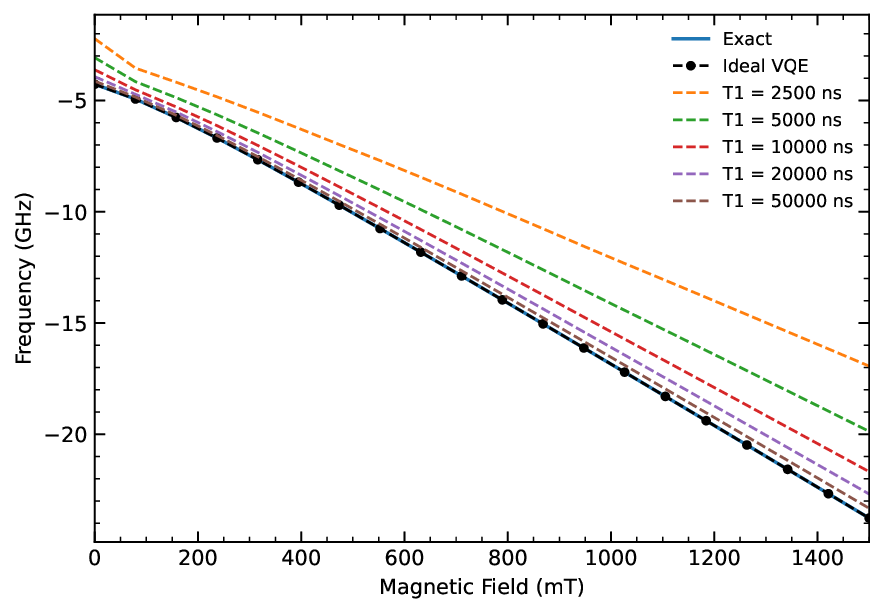}
\caption{Ground-state energy of the $^{87}$Rb hyperfine Hamiltonian under different $T_1$ relaxation times. Longer relaxation times reduce energy deviations and recover the ideal VQE solution.}
\label{fig:RbT1Energy}
\end{minipage}
\hfill
\begin{minipage}[t]{0.48\textwidth}
\centering
\includegraphics[width=\textwidth]{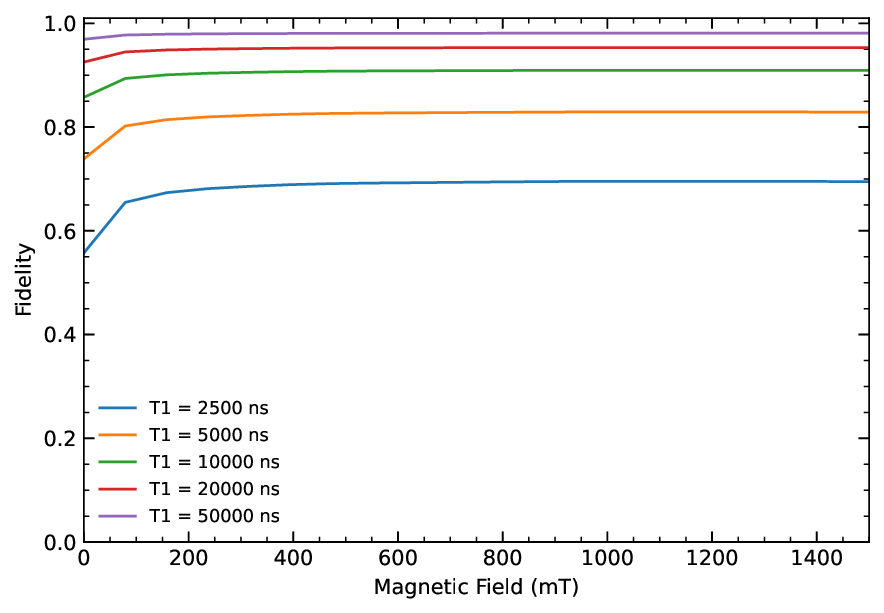}
\caption{Ground-state fidelity of the three-qubit VQE circuit under $T_1$ relaxation noise. Increasing the relaxation time improves the state fidelity, which approaches unity for long-lived qubits.}
\label{fig:RbT1Fidelity}
\end{minipage}
\end{figure}

 The three-qubit VQE circuit contains multiple gate layers and two-qubit entangling operations,so gate-level amplitude damping accumulates across the circuit and shifts the measured Hamiltonian expectation value away from the ideal ground state.
Figure~\ref{fig:RbT1Energy} presents the ground-state energy obtained from gate-level Kraus-channel simulations under different $T_1$ relaxation times. The solid curve represents the exact diagonalized ground-state energy, whereas the dashed black markers denote the ideal noiseless VQE result.

Across $0$ to $1500~\mathrm{mT}$, the ideal VQE energy closely matches the exact ground-state curve, decreasing from approximately $-4.27~\mathrm{GHz}$ at $0~\mathrm{mT}$ to around $-23.8~\mathrm{GHz}$ at $1500~\mathrm{mT}$. For short relaxation times ($T_1 = 2500$~ns), the calculated energies shift noticeably upward from the exact solution (starting near $-2.1$~GHz at $0$~mT and reaching around $-16.9$~GHz at $1500$~mT). Because hardware $T_1$ damping relaxes qubits toward the computational state $\vert 000\rangle$---which encodes the highest-energy stretched atomic state $\vert m_I = +\tfrac{3}{2}, m_J = +\tfrac{1}{2}\rangle$ ($\vert F=2, m_F=+2\rangle$) in Table \ref{tab:nuclear_mapping}, qubit decay systematically populates higher-energy atomic sublevels during circuit execution.
 Increasing $T_1$ through $5000$, $10000$, and $20000~\mathrm{ns}$ progressively reduces the damping probability and brings the noisy VQE energy closer to the ideal and exact curves, with $T_1 = 50000~\mathrm{ns}$ tracking closely near the reference across the field range.

The corresponding state fidelities are shown separately in Fig.~\ref{fig:RbT1Fidelity}, increasing monotonically with $T_1$. At $T_1 = 2500~\mathrm{ns}$, the fidelity rises from roughly $0.56$ at $0~\mathrm{mT}$ to about $0.70$ at higher fields, increasing with longer relaxation times to around $0.83$ ($5000~\mathrm{ns}$), $0.91$ ($10000~\mathrm{ns}$), $0.95$ ($20000~\mathrm{ns}$), and $\approx 0.98$ ($50000~\mathrm{ns}$).

\subsubsection{$T_2$ Dephasing noise}

\begin{figure}[htbp]
\centering
\begin{minipage}[t]{0.48\textwidth}
\centering
\includegraphics[width=\textwidth]{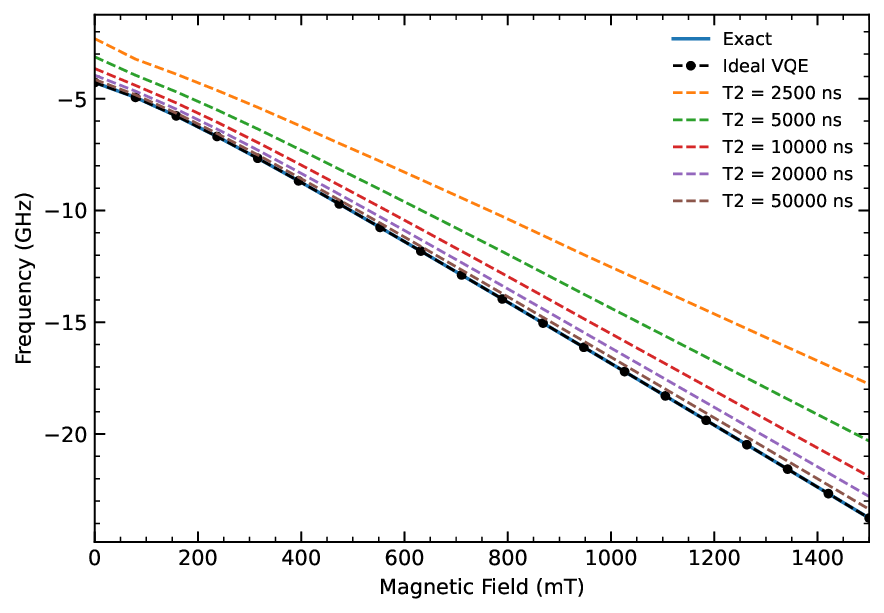}
\caption{Ground-state energy obtained using VQE under different $T_2$ coherence times. Longer coherence times preserve the quantum superposition and improve agreement with the exact Breit--Rabi solution.}
\label{fig:12}
\end{minipage}
\hfill
\begin{minipage}[t]{0.48\textwidth}
\centering
\includegraphics[width=\textwidth]{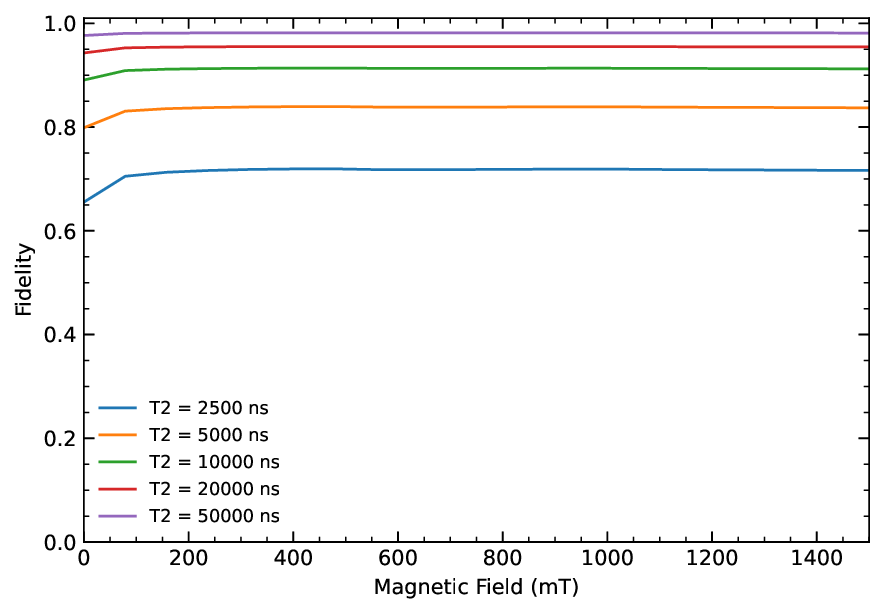}
\caption{Ground-state fidelity under $T_2$ dephasing noise. The fidelity approaches unity with increasing coherence time, demonstrating that longer phase coherence significantly improves VQE performance.}
\label{fig:RbT2Fidelity}
\end{minipage}
\end{figure}

Figure~\ref{fig:12} illustrates the ground-state energies obtained in the presence of gate-level dephasing noise for $T_2 \in \{2.5, 5, 10, 20, 50\}~\mu\mathrm{s}$ ($2500$--$50000~\mathrm{ns}$).

As with relaxation, shorter $T_2$ times produce a clear upward shift in the estimated frequency relative to the ideal VQE and exact curves (starting near $-2.2~\mathrm{GHz}$ at $0~\mathrm{mT}$ and reaching around $-17.7~\mathrm{GHz}$ at $1500~\mathrm{mT}$ for $T_2 = 2500~\mathrm{ns}$) due to loss of off-diagonal phase coherence across the three-qubit state. Increasing $T_2$ across $5000$, $10000$, $20000$, and $50000~\mathrm{ns}$ suppresses dephasing and brings the VQE energies progressively closer to the noiseless reference across the entire magnetic-field range.

The corresponding state fidelities are presented in Fig.~\ref{fig:RbT2Fidelity}, improving steadily as the dephasing time increases. For $T_2 = 2500~\mathrm{ns}$, the fidelity starts near $0.65$ at $0~\mathrm{mT}$ and levels off around $0.71$ at higher fields, while increasing $T_2$ raises the fidelity to roughly $0.84$ ($5000~\mathrm{ns}$), $0.91$ ($10000~\mathrm{ns}$), $0.96$ ($20000~\mathrm{ns}$), and $\approx 0.98$ ($50000~\mathrm{ns}$) across the magnetic-field sweep.

\subsubsection{Magnetic-field dependence of the ground-state population}

\begin{figure}[htbp]
\centering
\includegraphics[width=0.7\textwidth]{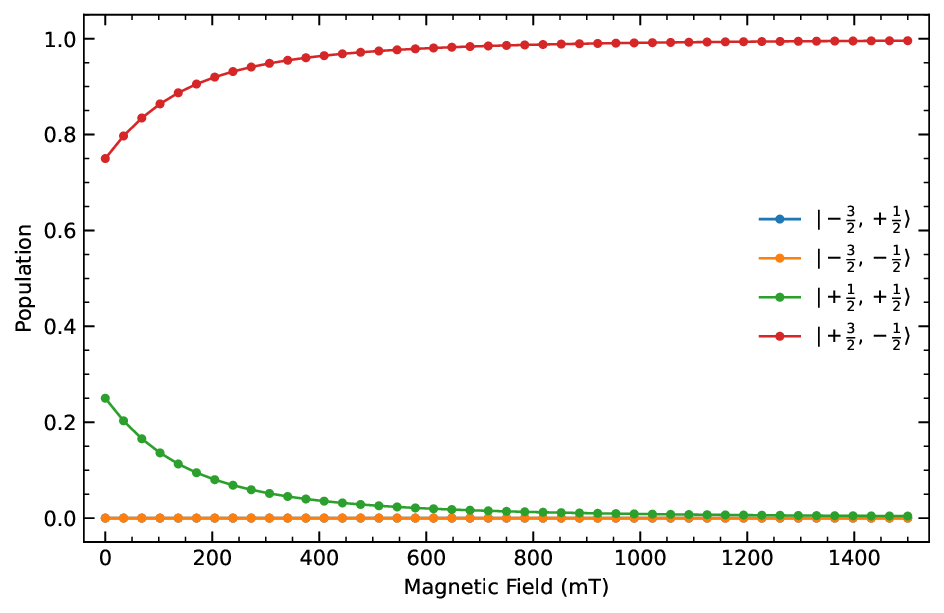}
\caption{Magnetic-field dependence of the dominant hyperfine basis-state populations for the ground state of $^{87}$Rb. Increasing magnetic field suppresses hyperfine mixing and drives the system toward a single Zeeman-dominated basis state.}
\label{fig:RbPopulation}
\end{figure}

The evolution of the $^{87}$Rb hyperfine ground state with magnetic field can be understood by examining the dominant basis-state populations of the optimized three-qubit variational statevector across the $0$ to $1500~\mathrm{mT}$ sweep. Figure~\ref{fig:RbPopulation} shows the probabilities of the dominant basis components of the VQE ground state as the magnetic field increases.

At low magnetic fields, the hyperfine interaction  mixes nuclear ($I = \frac{3}{2}$) and electronic ($J = \frac{1}{2}$) spin configurations, resulting in shared weight across basis states. As the magnetic field increases toward $1500~\mathrm{mT}$, the electronic Zeeman term $\mu_B g_J B$ becomes progressively stronger than the hyperfine coupling, driving the variational ground state toward a single dominant spin configuration while suppressing the remaining components.

Specifically, the dominant ground-state basis component $|+\frac{3}{2},-\frac{1}{2}\rangle$ grows from approximately $0.75$ at zero magnetic field to nearly unity at $1500~\mathrm{mT}$, while the competing component $|+\frac{1}{2},+\frac{1}{2}\rangle$ decreases from approximately $0.25$ toward zero and the other basis components remain negligible across the sweep.

This behavior reflects the crossover from the hyperfine-coupled regime at low fields to the Zeeman-dominated regime at high fields, where the ground state approaches a nearly unentangled single-component state. Because less quantum superposition and entanglement are required at high magnetic fields, the resulting state experiences smaller cumulative decoherence losses in both the $T_1$ and $T_2$ simulations, consistent with the rise in state fidelity with increasing magnetic field.
\section{Variational Quantum Deflation for excited-state energy estimation}
\label{sec:vqd}

The variational quantum eigensolver (VQE) is mainly used to estimate the ground-state energy of a quantum system. However, studying the excited states is also important for understanding the energy-level structure of atoms, particularly in the presence of an external magnetic field. To extend the present study beyond ground-state energy estimation, the variational quantum deflation (VQD) method was also considered to investigate the excited-state energy levels.

VQD extends the conventional VQE method by introducing an additional penalty term into the cost function. This term helps prevent the optimization from converging to an eigenstate that has already been determined. The ground-state energy is first obtained using the standard VQE procedure,

\begin{equation}
E_0(B)=
\min_{\boldsymbol{\theta}_0}
\langle\psi(\boldsymbol{\theta}_0)|
H(B)|
\psi(\boldsymbol{\theta}_0)\rangle,
\end{equation}

where $H(B)$ represents the atomic Hamiltonian in the presence of an external magnetic field $B$, and $\boldsymbol{\theta}_0$ denotes the variational parameters.

After obtaining the ground state $|\psi_0\rangle$, the first excited state can be estimated by minimizing the following modified cost function:

\begin{equation}
\begin{aligned}
C_1(\boldsymbol{\theta}_1;B)
={}&
\langle\psi(\boldsymbol{\theta}_1)|
H(B)|
\psi(\boldsymbol{\theta}_1)\rangle
\\
&+\beta_0
|\langle\psi_0|\psi(\boldsymbol{\theta}_1)\rangle|^2,
\end{aligned}
\end{equation}

where $\beta_0$ is a positive penalty parameter. The second term penalizes the overlap between the trial state and the previously obtained ground state. As a result, the optimization is encouraged to identify a state with a higher energy and reduced overlap with the ground state.

The same procedure can be extended to higher excited states. In general, the cost function for the $k$-th excited state is given by

\begin{equation}
\begin{aligned}
C_k(\boldsymbol{\theta}_k;B)
={}&
\langle\psi(\boldsymbol{\theta}_k)|
H(B)|
\psi(\boldsymbol{\theta}_k)\rangle
\\
&+\sum_{i=0}^{k-1}
\beta_i
|\langle\psi_i|\psi(\boldsymbol{\theta}_k)\rangle|^2,
\end{aligned}
\end{equation}

where $|\psi_i\rangle$ represents the previously optimized eigenstates and $\beta_i$ denotes the corresponding penalty parameters. By minimizing this cost function successively, the lower-energy states are excluded from the optimization, allowing higher excited states to be estimated. The penalty parameters should be chosen carefully: values that are too small may not sufficiently suppress overlap with lower states, whereas excessively large values can make the optimization difficult.

In the present study, VQD was used to extend the analysis of the magnetic-field dependence of the atomic energy levels beyond the ground state. For each value of the applied magnetic field, the corresponding Hamiltonian was considered, and the excited-state energies were obtained through the successive optimization procedure. The physical energy of each state was calculated using the expectation value of the original Hamiltonian,

\begin{equation}
E_k(B)=
\langle\psi_k(B)|
H(B)|
\psi_k(B)\rangle.
\end{equation}

It is important to note that the penalty terms are included only in the optimization process and do not represent additional physical interactions in the atomic Hamiltonian.

For hydrogen ($^{1}\text{H}$), the four-level hyperfine--Zeeman system ($I=\frac{1}{2}$, $J=\frac{1}{2}$) is mapped onto two qubits and simulated across magnetic fields from $0$ to $200\text{ mT}$, resolving all four hyperfine sublevels ($m_F = \pm 1$ and the upper/lower $m_F = 0$ branches) as they evolve from the low-field Zeeman regime into the high-field Paschen--Back regime. For rubidium-87 ($^{87}\text{Rb}$), the eight-level hyperfine--Zeeman system ($I=\frac{3}{2}$, $J=\frac{1}{2}$) is mapped onto three qubits and simulated across $0\text{–}1500\text{ mT}$, capturing the full manifold of $F=2$ and $F=1$ magnetic sublevels across the hyperfine Paschen--Back crossover. For lithium-6 ($^{6}\text{Li}$), the six-dimensional physical space ($I=1$, $J=\frac{1}{2}$) embedded into three qubits is simulated across $0\text{–}150\text{ mT}$ with a positive energy shift ($+5.0\text{ GHz}$) applied to the unphysical padding states $|110\rangle$ and $|111\rangle$, preventing convergence onto zero-energy unphysical modes while resolving all six physical states across the $F=\frac{3}{2}$ and $F=\frac{1}{2}$ manifolds. Notably, in the hydrogen VQD calculations in Table \ref{tab:vqd_breit_rabi}, the error remains on the order of $10^{-8}$--$10^{-6}$~MHz across nearly the entire magnetic-field sweep, except at $B = 5.1$~mT where the errors for the $m_F = +1$ and $m_F = 0$~(upper) states momentarily rise to $1.85 \times 10^{-1}$~MHz. This localized deviation may be associated with the near-degeneracy of the \(F=1\) triplet sublevels in the weak-field regime, where the small energy separations make it more challenging for successive VQD optimization steps to distinguish the individual eigenstates. As the magnetic field increases, the Zeeman interaction lifts the degeneracy, improving the separation of the energy levels.

For $^{87}\text{Rb}$ and $^{6}\text{Li}$, which span larger six and eight-level manifolds across the magnetic-field sweep, the full VQD energy-level trajectories are presented visually in Appendix~\ref{AppendixB} (Fig.~\ref{fig:appendix_breit_rabi_all}) rather than in extended tabular listings. They show the variation of the estimated energy levels with the applied magnetic field and provide a broader view of the atomic spectra. These results complete the results in the ground state with the VQE and show the application of variational quantum algorithms also in the study of excited states of atomic systems.

\section{Computational cost and resource requirements}
\label{sec:computational_resources}

The variational simulations presented in this work were performed using Python and Qiskit-based quantum simulation frameworks. The computational requirements depend on the number of qubits, the variational ansatz, and the optimization procedure employed for each atomic system.

For hydrogen, a two-qubit representation was used with a custom parameterized quantum circuit containing six variational parameters and two CNOT gates. The same ansatz was employed for both VQE and VQD calculations. The optimization was performed using the BFGS algorithm with a maximum iteration limit of 500 for each optimization run. 

For $^{87}$Rb, the atomic Hamiltonian was mapped onto a three-qubit representation. The VQE calculation employed a \texttt{RealAmplitudes} ansatz with two repetitions, resulting in nine variational parameters ($N_{\text{params}} = n(r + 1)$, where $n$ is the number of qubits and $r$ is the number of repetitions). The COBYLA optimizer was used with a maximum iteration limit of 800. For the VQD calculation, a \texttt{RealAmplitudes} ansatz with three repetitions and twelve variational parameters was employed, as the additional repetition increases circuit expressibility and entanglement capacity needed to resolve multiple excited states accurately across the eight-dimensional Hilbert space (whereas two repetitions sufficed for the single ground state in VQE). The excited-state optimization was performed using COBYLA with a maximum iteration limit of 1000 and an overlap-based penalty coefficient of $\beta = 100$ (used across all atoms, with Hamiltonians scaled in dimensionless units of the hyperfine constant $A$ during optimization), chosen to sufficiently penalize non-orthogonality with lower-lying eigenstates relative to the characteristic atomic energy scale so that higher excited states do not collapse onto previously found states during optimization.

The computational requirements of the simulations are summarized in Table~\ref{tab:computational_resources}. The number of optimization runs also differs between the calculations because multiple initial parameter sets were used in selected simulations to improve the reliability of the optimization.

\begin{table*}[htbp]
\centering
\caption{Summary of the quantum circuit configurations and
optimization settings used for hydrogen and $^{87}$Rb.}
\label{tab:computational_resources}
\begin{tabular}{lcccc}
\hline
Parameter & H (VQE) & H (VQD) &
$^{87}$Rb (VQE) & $^{87}$Rb (VQD) \\
\hline
Number of qubits & 2 & 2 & 3 & 3 \\
Ansatz & Custom & Custom &
RealAmplitudes & RealAmplitudes \\
Repetitions & -- & -- & 2 & 3 \\
Variational parameters & 6 & 6 & 9 & 12 \\
CNOT gates & 2 & 2 & 6 & 9 \\
Optimizer & BFGS & BFGS &
COBYLA & COBYLA \\
Maximum iterations & 500 & 500 & 800 & 1000 \\
Magnetic-field points & 20 & 40 & 20 & 31 \\
Optimization runs & 20 & 160 & 29 & 520 \\
\hline
\end{tabular}
\end{table*}

The computational cost of variational quantum algorithms is influenced by both the circuit complexity and the number of energy evaluations required during optimization. In the present simulations, the hydrogen calculations involve a relatively small number of qubits and variational parameters, whereas the $^{87}$Rb calculations require a larger variational circuit to represent the eight-dimensional atomic Hilbert space. In addition, VQD requires successive optimization of excited states, with overlap penalties introduced to suppress contributions from previously determined states. Consequently, the number of optimization runs increases compared with the ground-state VQE calculations.

The present calculations were carried out using classical quantum-state simulation rather than physical quantum hardware. Therefore, the results demonstrate the applicability of variational quantum algorithms to the atomic systems considered, but do not establish a quantum computational advantage. For larger atomic systems, the number of qubits and the complexity of the variational circuits are expected to increase. The associated optimization cost may also become more demanding because of the larger Hilbert space, increased circuit depth, and additional measurements required for Hamiltonian expectation values and state overlaps.

\section{Conclusion}\label{Sec7}

In this work, the Variational Quantum Eigensolver (VQE) was used to investigate the hyperfine structure of hydrogen ($^{1}\text{H}$) and a series of alkali atoms ($^{6}\text{Li}$, $^{7}\text{Li}$, $^{23}\text{Na}$, $^{39}\text{K}$, and $^{87}\text{Rb}$) in the presence of an external magnetic field. The atomic Hamiltonians were constructed by incorporating the hyperfine interaction described by the Breit--Rabi model, together with the electronic and nuclear Zeeman interactions. These Hamiltonians were subsequently mapped onto qubit operators expressed in terms of Pauli matrices—including an energy-penalized subspace padding scheme for the six-dimensional $^{6}\text{Li}$ manifold—allowing their energy spectra to be studied using parameterized quantum circuits.

For hydrogen, a six-parameter two-qubit ansatz built from $\mathrm{RY}$, $\mathrm{RZ}$, and $\mathrm{CNOT}$ gates ($8$ gates, circuit depth $d = 5$) and optimized with \texttt{BFGS} was used to estimate the ground-state energy over $0$--$20~\mathrm{mT}$, showing close agreement with the analytical Breit--Rabi solution. Comparable accuracy was obtained across the alkali isotopes; in particular, $^{87}\text{Rb}$ was evaluated over $0$--$1500~\mathrm{mT}$ using a three-qubit \texttt{RealAmplitudes} ansatz (\texttt{reps=2}, full entanglement; $15$ decomposed gates and circuit depth $d = 9$) optimized with \texttt{COBYLA}. The close agreement between the variational and exact results confirms the accuracy of the Hamiltonian mapping and the effectiveness of the selected quantum circuits, while the evolution of the dominant basis-state populations illustrates the crossover from hyperfine mixing at low fields to Zeeman dominance at high magnetic fields.

The practical performance of the variational approach was further examined by applying gate-level $T_1$ amplitude-damping and $T_2$ phase-damping Kraus channels after each single-qubit ($\tau_{1\mathrm{q}} = 50~\mathrm{ns}$) and two-qubit ($\tau_{2\mathrm{q}} = 300~\mathrm{ns}$) gate across coherence times $T_1, T_2 \in \{2.5, 5, 10, 20, 50\}~\mu\mathrm{s}$ ($2500$--$50000~\mathrm{ns}$). As expected, cumulative gate-level decoherence introduced upward shifts in the estimated energies and reduced state fidelity—more noticeably in the three-qubit $^{87}\text{Rb}$ circuit than in the two-qubit hydrogen circuit—while fidelity increased monotonically with longer coherence times (and trended upward with magnetic field in $^{87}\text{Rb}$ as the ground state became less entangled). These observations provide a clear indication of how gate-level noise affects the proposed circuits on noisy intermediate-scale quantum (NISQ) devices.

The study was also extended beyond ground-state energy estimation by employing the Variational Quantum Deflation (VQD) method. By introducing overlap-based penalty terms into the variational cost function, VQD enabled successive estimation of excited-state energies across the Zeeman-to-Paschen--Back transition while suppressing contributions from previously determined lower-energy states. The resulting energy-level diagrams, presented in Appendix~B, capture the magnetic-field evolution of the full hyperfine manifolds and demonstrate that variational quantum algorithms can be applied to both ground- and excited-state atomic spectroscopy.

The computational requirements of the VQE and VQD calculations were also compared for hydrogen and $^{87}\text{Rb}$, showing how resource overhead scales with qubit count, ansatz expressibility, and optimization strategy. While the two-qubit hydrogen system required a shallow circuit ($d = 5$), the larger Hilbert space of $^{87}\text{Rb}$ required deeper three-qubit \texttt{RealAmplitudes} circuits (increasing from \texttt{reps=2} in VQE to \texttt{reps=3} in VQD to resolve excited states). Furthermore, VQD required substantially more optimization runs than ground-state VQE because each successive excited state necessitated evaluating overlap penalties against all previously determined eigenstates.

Because all simulations were carried out using classical statevector and density-matrix frameworks rather than physical quantum hardware, these results establish the accuracy, circuit requirements, and noise sensitivity of VQE and VQD for hyperfine systems without claiming a quantum computational advantage. In conclusion, we have shown here that magnetically sensitive atomic spectra can be computed with shallow variational circuits and that our approach will be viable. A particularly exciting direction for future work includes implementing on quantum hardware (including error mitigation) these algorithms, as well as designing further symmetry-adapted ansätze that reduce circuit depth, and applying the method to larger nuclear spins, multi-electron systems, and time-dependent magnetic fields.

\bmhead{Acknowledgements}

The authors gratefully acknowledge the financial support provided by
DST-ANRF (SUR/2022/003354).

\appendix
\section{Qubit mapping}\label{AppendixA}
\subsection{Qubit mapping of the $^{87}$Rb hyperfine Hamiltonian}

This appendix presents the complete derivation of the qubit Hamiltonian used in the Variational Quantum Eigensolver (VQE) simulation of the $^{87}$Rb hyperfine ground state. The derivation begins from the physical spin Hamiltonian and proceeds to its decomposition into Pauli operators acting on three qubits.

The hyperfine Hamiltonian of the $^{87}$Rb ground state in an external magnetic field is

\begin{equation}
H
=
A\left(I_xJ_x+I_yJ_y+I_zJ_z\right)
+\mu_Bg_JBJ_z
-\mu_Ng_IBI_z,
\end{equation}

where the electron spin is $J=\frac12$ and the nuclear spin is $I=\frac32$.

The electron spin operators are represented directly by the Pauli matrices,

\begin{equation}
J_x=\frac12X,\qquad
J_y=\frac12Y,\qquad
J_z=\frac12Z.
\end{equation}

The nuclear spin operators are $4\times4$ matrices. The matrix representation of $I_z$ is

\begin{equation}
I_z=
\begin{pmatrix}
\frac32&0&0&0\\
0&\frac12&0&0\\
0&0&-\frac12&0\\
0&0&0&-\frac32
\end{pmatrix}.
\end{equation}

Any traceless diagonal two-qubit operator can be expanded as

\begin{equation}
I_z
=
a(Z\otimes I)
+
b(I\otimes Z)
+
c(Z\otimes Z).
\end{equation}

The required tensor-product matrices are

\begin{equation}
Z\otimes I=
\begin{pmatrix}
1&0&0&0\\
0&1&0&0\\
0&0&-1&0\\
0&0&0&-1
\end{pmatrix},
\end{equation}

\begin{equation}
I\otimes Z=
\begin{pmatrix}
1&0&0&0\\
0&-1&0&0\\
0&0&1&0\\
0&0&0&-1
\end{pmatrix},
\end{equation}

\begin{equation}
Z\otimes Z=
\begin{pmatrix}
1&0&0&0\\
0&-1&0&0\\
0&0&-1&0\\
0&0&0&1
\end{pmatrix}.
\end{equation}

Hence

\begin{equation}
\begin{aligned}
&a(Z\otimes I)
+b(I\otimes Z)
+c(Z\otimes Z)\\
&\qquad =
\begin{pmatrix}
a+b+c & 0 & 0 & 0\\
0 & a-b-c & 0 & 0\\
0 & 0 & -a+b-c & 0\\
0 & 0 & 0 & -a-b+c
\end{pmatrix}.
\end{aligned}
\end{equation}

Comparing with the physical matrix gives

\begin{align}
a+b+c&=\frac32,\\
a-b-c&=\frac12,\\
-a+b-c&=-\frac12,\\
-a-b+c&=-\frac32.
\end{align}

Solving,

\begin{equation}
a=1,\qquad
b=\frac12,\qquad
c=0.
\end{equation}

Therefore,

\begin{equation}
\boxed{
I_z
=
Z\otimes I
+
\frac12(I\otimes Z)
}
\end{equation}

The matrix form of $I_x$ is

\begin{equation}
I_x
=
\frac12
\begin{pmatrix}
0&\sqrt3&0&0\\
\sqrt3&0&2&0\\
0&2&0&\sqrt3\\
0&0&\sqrt3&0
\end{pmatrix}.
\end{equation}

Since $I_x$ contains only real off-diagonal elements, it can be expanded as

\begin{equation}
I_x
=
a(I\otimes X)
+b(X\otimes X)
+c(Y\otimes Y).
\end{equation}

The corresponding tensor products are

\begin{equation}
I\otimes X=
\begin{pmatrix}
0&1&0&0\\
1&0&0&0\\
0&0&0&1\\
0&0&1&0
\end{pmatrix},
\end{equation}

\begin{equation}
X\otimes X=
\begin{pmatrix}
0&0&0&1\\
0&0&1&0\\
0&1&0&0\\
1&0&0&0
\end{pmatrix},
\end{equation}

\begin{equation}
Y\otimes Y=
\begin{pmatrix}
0&0&0&-1\\
0&0&1&0\\
0&1&0&0\\
-1&0&0&0
\end{pmatrix}.
\end{equation}

Matching the matrix elements yields

\begin{equation}
a=\frac{\sqrt3}{2},
\qquad
b=\frac12,
\qquad
c=\frac12.
\end{equation}

Thus,

\begin{equation}
\boxed{
I_x
=
\frac{\sqrt3}{2}(I\otimes X)
+\frac12(X\otimes X)
+\frac12(Y\otimes Y)
}
\end{equation}

The matrix representation of $I_y$ is

\begin{equation}
I_y=
\frac12
\begin{pmatrix}
0&-i\sqrt3&0&0\\
i\sqrt3&0&-2i&0\\
0&2i&0&-i\sqrt3\\
0&0&i\sqrt3&0
\end{pmatrix}.
\end{equation}

Only imaginary off-diagonal Pauli strings contribute,

\begin{equation}
I_y
=
a(I\otimes Y)
+b(Y\otimes X)
+c(X\otimes Y).
\end{equation}

Comparing the matrix elements gives

\begin{equation}
a=\frac{\sqrt3}{2},
\qquad
b=\frac12,
\qquad
c=-\frac12.
\end{equation}

Hence,

\begin{equation}
\boxed{
I_y
=
\frac{\sqrt3}{2}(I\otimes Y)
+\frac12(Y\otimes X)
-\frac12(X\otimes Y)
}
\end{equation}


Using the compact tensor-product notation $P_1 P_2 P_3 \equiv P_1 \otimes P_2 \otimes P_3$, substituting the above decompositions into the hyperfine interaction terms gives

\begin{align}
I_xJ_x
&=
\frac{\sqrt3}{4}(IXX)
+\frac14(XXX)
+\frac14(YYX),
\\
I_yJ_y
&=
\frac{\sqrt3}{4}(IYY)
+\frac14(YXY)
-\frac14(XYY),
\\
I_zJ_z
&=
\frac12(ZIZ)
+\frac14(IZZ).
\end{align}

The Zeeman interaction terms become

\begin{align}
\mu_Bg_JBJ_z
&=
\frac{\mu_Bg_JB}{2}(IIZ),\\
\mu_Ng_IBI_z
&=
\mu_Ng_IB
\left(
ZII+\frac12IZI
\right).
\end{align}

Finally, combining all terms into the full Hamiltonian yields

\begin{align}
H
=&\;
c_1(IXX+IYY)
+c_2(XXX+YXY+YYX-XYY)
\nonumber\\
&
+c_3IZZ
+c_4ZIZ
+c_5IIZ
+c_6ZII
+c_7IZI,
\end{align}

where

\begin{align}
c_1&=\frac{A\sqrt3}{4},
&
c_2&=\frac{A}{4},
&
c_3&=\frac{A}{4},
\nonumber\\
c_4&=\frac{A}{2},
&
c_5&=\frac{\mu_Bg_JB}{2},
&
c_6&=-\mu_Ng_IB,
&
c_7&=-\frac{\mu_Ng_IB}{2}.
\end{align}

\subsection{Qubit mapping of the $^{6}$Li hyperfine Hamiltonian}

This appendix presents the complete derivation of the qubit Hamiltonian used in the Variational Quantum Eigensolver (VQE) simulation of the $^{6}$Li hyperfine ground state. The derivation begins from the physical spin Hamiltonian and proceeds to its decomposition into Pauli operators acting on three qubits, taking into account the embedding of the 6-dimensional physical Hilbert space into an 8-dimensional 3-qubit space.

The hyperfine Hamiltonian of the $^{6}$Li ground state in an external magnetic field is

\begin{equation}
H
=
A\left(I_xJ_x+I_yJ_y+I_zJ_z\right)
+\mu_Bg_JBJ_z
-\mu_Ng_IBI_z,
\end{equation}

where the electron spin is $J=\frac12$ and the nuclear spin is $I=1$.

The electron spin operators are represented directly by the single-qubit Pauli matrices,

\begin{equation}
J_x=\frac12X,\qquad
J_y=\frac12Y,\qquad
J_z=\frac12Z.
\end{equation}

The nuclear spin operators are $4\times4$ matrices in the two-qubit space, where the fourth state ($|11\rangle$) serves as an unphysical padding state.

The matrix representation of $I_z$ in the two-qubit computational basis $\{|00\rangle, |01\rangle, |10\rangle, |11\rangle\}$ is

\begin{equation}
I_z=
\begin{pmatrix}
1&0&0&0\\
0&0&0&0\\
0&0&-1&0\\
0&0&0&0
\end{pmatrix}.
\end{equation}

Any diagonal two-qubit operator can be expanded as

\begin{equation}
I_z
=
a(Z\otimes I)
+
b(I\otimes Z)
+
c(Z\otimes Z).
\end{equation}

The required tensor-product matrices are

\begin{equation}
Z\otimes I=
\begin{pmatrix}
1&0&0&0\\
0&1&0&0\\
0&0&-1&0\\
0&0&0&-1
\end{pmatrix},
\end{equation}

\begin{equation}
I\otimes Z=
\begin{pmatrix}
1&0&0&0\\
0&-1&0&0\\
0&0&1&0\\
0&0&0&-1
\end{pmatrix},
\end{equation}

\begin{equation}
Z\otimes Z=
\begin{pmatrix}
1&0&0&0\\
0&-1&0&0\\
0&0&-1&0\\
0&0&0&1
\end{pmatrix}.
\end{equation}

Hence,

\begin{equation}
\begin{aligned}
&a(Z\otimes I)
+b(I\otimes Z)
+c(Z\otimes Z)\\
&\qquad =
\begin{pmatrix}
a+b+c & 0 & 0 & 0\\
0 & a-b-c & 0 & 0\\
0 & 0 & -a+b-c & 0\\
0 & 0 & 0 & -a-b+c
\end{pmatrix}.
\end{aligned}
\end{equation}

Comparing with the physical matrix gives

\begin{align}
a+b+c&=1,\\
a-b-c&=0,\\
-a+b-c&=-1,\\
-a-b+c&=0.
\end{align}

Solving this system of linear equations yields

\begin{equation}
a=\frac12,\qquad
b=0,\qquad
c=\frac12.
\end{equation}

Therefore,

\begin{equation}
\boxed{
I_z
=
\frac12(Z\otimes I)
+
\frac12(Z\otimes Z)
}
\end{equation}

The matrix form of $I_x$ for $I=1$ is

\begin{equation}
I_x
=
\frac{1}{\sqrt{2}}
\begin{pmatrix}
0&1&0&0\\
1&0&1&0\\
0&1&0&0\\
0&0&0&0
\end{pmatrix}.
\end{equation}

Since $I_x$ contains only real off-diagonal elements, it can be expanded as

\begin{equation}
I_x
=
a(I\otimes X)
+b(Z\otimes X)
+c(X\otimes X)
+d(Y\otimes Y).
\end{equation}

The corresponding tensor products are

\begin{equation}
I\otimes X=
\begin{pmatrix}
0&1&0&0\\
1&0&0&0\\
0&0&0&1\\
0&0&1&0
\end{pmatrix},
\qquad
Z\otimes X=
\begin{pmatrix}
0&1&0&0\\
1&0&0&0\\
0&0&0&-1\\
0&0&-1&0
\end{pmatrix},
\end{equation}

\begin{equation}
X\otimes X=
\begin{pmatrix}
0&0&0&1\\
0&0&1&0\\
0&1&0&0\\
1&0&0&0
\end{pmatrix},
\qquad
Y\otimes Y=
\begin{pmatrix}
0&0&0&-1\\
0&0&1&0\\
0&1&0&0\\
-1&0&0&0
\end{pmatrix}.
\end{equation}

Matching the matrix elements yields

\begin{equation}
a=\frac{1}{2\sqrt{2}},
\qquad
b=\frac{1}{2\sqrt{2}},
\qquad
c=\frac{1}{2\sqrt{2}},
\qquad
d=\frac{1}{2\sqrt{2}}.
\end{equation}

Thus,

\begin{equation}
\boxed{
I_x
=
\frac{1}{2\sqrt{2}}(I\otimes X)
+\frac{1}{2\sqrt{2}}(Z\otimes X)
+\frac{1}{2\sqrt{2}}(X\otimes X)
+\frac{1}{2\sqrt{2}}(Y\otimes Y)
}
\end{equation}

The matrix representation is

\begin{equation}
I_y=
\frac{1}{\sqrt{2}i}
\begin{pmatrix}
0&1&0&0\\
-1&0&1&0\\
0&-1&0&0\\
0&0&0&0
\end{pmatrix}
=
\frac{1}{\sqrt{2}}
\begin{pmatrix}
0&-i&0&0\\
i&0&-i&0\\
0&i&0&0\\
0&0&0&0
\end{pmatrix}.
\end{equation}

Only imaginary off-diagonal Pauli strings contribute,

\begin{equation}
I_y
=
a(I\otimes Y)
+b(Z\otimes Y)
+c(Y\otimes X)
+d(X\otimes Y).
\end{equation}

The corresponding tensor products are

\begin{equation}
I\otimes Y=
\begin{pmatrix}
0&-i&0&0\\
i&0&0&0\\
0&0&0&-i\\
0&0&i&0
\end{pmatrix},
\qquad
Z\otimes Y=
\begin{pmatrix}
0&-i&0&0\\
i&0&0&0\\
0&0&0&i\\
0&0&-i&0
\end{pmatrix},
\end{equation}

\begin{equation}
Y\otimes X=
\begin{pmatrix}
0&0&0&-i\\
0&0&-i&0\\
0&i&0&0\\
i&0&0&0
\end{pmatrix},
\qquad
X\otimes Y=
\begin{pmatrix}
0&0&0&-i\\
0&0&i&0\\
0&-i&0&0\\
i&0&0&0
\end{pmatrix}.
\end{equation}

Comparing the matrix elements gives

\begin{equation}
a=\frac{1}{2\sqrt{2}},
\qquad
b=\frac{1}{2\sqrt{2}},
\qquad
c=\frac{1}{2\sqrt{2}},
\qquad
d=-\frac{1}{2\sqrt{2}}.
\end{equation}

Hence,

\begin{equation}
\boxed{
I_y
=
\frac{1}{2\sqrt{2}}(I\otimes Y)
+\frac{1}{2\sqrt{2}}(Z\otimes Y)
+\frac{1}{2\sqrt{2}}(Y\otimes X)
-\frac{1}{2\sqrt{2}}(X\otimes Y)
}
\end{equation}

Substituting the above decompositions into the hyperfine Hamiltonian gives

\begin{align}
I_xJ_x
&=
\frac{1}{4\sqrt{2}}(IXX)
+\frac{1}{4\sqrt{2}}(ZXX)
+\frac14(XXX)
+\frac14(YYX),
\\
I_yJ_y
&=
\frac{1}{4\sqrt{2}}(IYY)
+\frac{1}{4\sqrt{2}}(ZYY)
+\frac14(YXY)
-\frac14(XYY),
\\
I_zJ_z
&=
\frac14(ZIZ)
+\frac14(ZZZ).
\end{align}

The Zeeman interaction becomes

\begin{align}
\mu_Bg_JBJ_z
&=
\frac{\mu_Bg_JB}{2}(IIZ),\\
-\mu_Ng_IBI_z
&=
-\mu_Ng_IB
\left(
\frac12ZII+\frac12ZZI
\right).
\end{align}

Finally,

\begin{align}
H
=&\;
c_1(IXX+ZXX+IYY+ZYY)
+c_2(XXX+YXY+YYX-XYY)
\nonumber\\
&
+c_3(ZIZ+ZZZ)
+c_4IIZ
+c_5ZII
+c_6ZZI,
\end{align}

where

\begin{align}
c_1&=\frac{A}{4\sqrt{2}},
&
c_2&=\frac{A}{4},
&
c_3&=\frac{A}{4},
\nonumber\\
c_4&=\frac{\mu_Bg_JB}{2},
&
c_5&=-\frac{\mu_Ng_IB}{2},
&
c_6&=-\frac{\mu_Ng_IB}{2}.
\end{align}

\section{VQD energy-level plots for Hydrogen and representative alkali isotopes}
\label{AppendixB}

This appendix presents the energy-level diagrams obtained using the Variational Quantum Deflation (VQD) method for hydrogen and the representative alkali isotopes considered in this work. The plots illustrate the variation of the estimated energy levels with the applied magnetic field, extending the ground-state analysis performed using the Variational Quantum Eigensolver (VQE) to excited states. These results provide a broader view of the magnetic-field-dependent hyperfine structure and Zeeman splitting of the atomic systems investigated.
\begin{table}[htbp]
\centering
\caption{Ground-state hyperfine coupling constants and Land\'e/nuclear $g$-factors for hydrogen and the alkali-metal isotopes investigated in this work.}
\label{tab:atomic_constants}
\begin{tabular}{lcccccc}
\hline
Isotope & Ground State & Qubits / Dim & $I$ & $A/h$ (MHz) & $g_J$ & $g_I$ ($\mu_B$ units) \\
\hline
$^{1}\text{H}$ & $1^{2}S_{1/2}$ & 2 qubits ($d=4$) & $1/2$ & $1420.405751$ & $2.002319304$ & $-0.003042065$ \\
$^{6}\text{Li}$ & $2^{2}S_{1/2}$ & 3 qubits ($d=6$) & $1$ & $152.1368407$ & $2.0023010$ & $-0.0004476540$ \\
$^{7}\text{Li}$ & $2^{2}S_{1/2}$ & 3 qubits ($d=8$) & $3/2$ & $401.7520433$ & $2.0023010$ & $-0.0011822130$ \\
$^{23}\text{Na}$ & $3^{2}S_{1/2}$ & 3 qubits ($d=8$) & $3/2$ & $885.8130644$ & $2.0022960$ & $-0.0008046108$ \\
$^{39}\text{K}$ & $4^{2}S_{1/2}$ & 3 qubits ($d=8$) & $3/2$ & $230.8598601$ & $2.00229421$ & $-0.00014193489$ \\
$^{87}\text{Rb}$ & $5^{2}S_{1/2}$ & 3 qubits ($d=8$) & $3/2$ & $3417.341305452145$ & $2.002331070$ & $-0.0009951414$ \\
\hline
\end{tabular}

\vspace{4pt}
\begin{minipage}{\linewidth}
\footnotesize
\textit{Note:} The effective nuclear g-factor is defined as
\[
g_I^{\mathrm{eff}}=-g_I^{(N)}\frac{\mu_N}{\mu_B},
\]
where $g_I^{(N)}$ is the conventional nuclear g-factor expressed
in nuclear magneton units. Accordingly, the nuclear Zeeman
interaction can equivalently be written as
$+\mu_B g_I^{\mathrm{eff}} B I_z$.
\end{minipage}
\end{table}
\begin{figure}[htbp]
  \centering
  
  \begin{subfigure}[b]{0.48\textwidth}
    \centering
    \includegraphics[width=\textwidth,height=4.0cm]{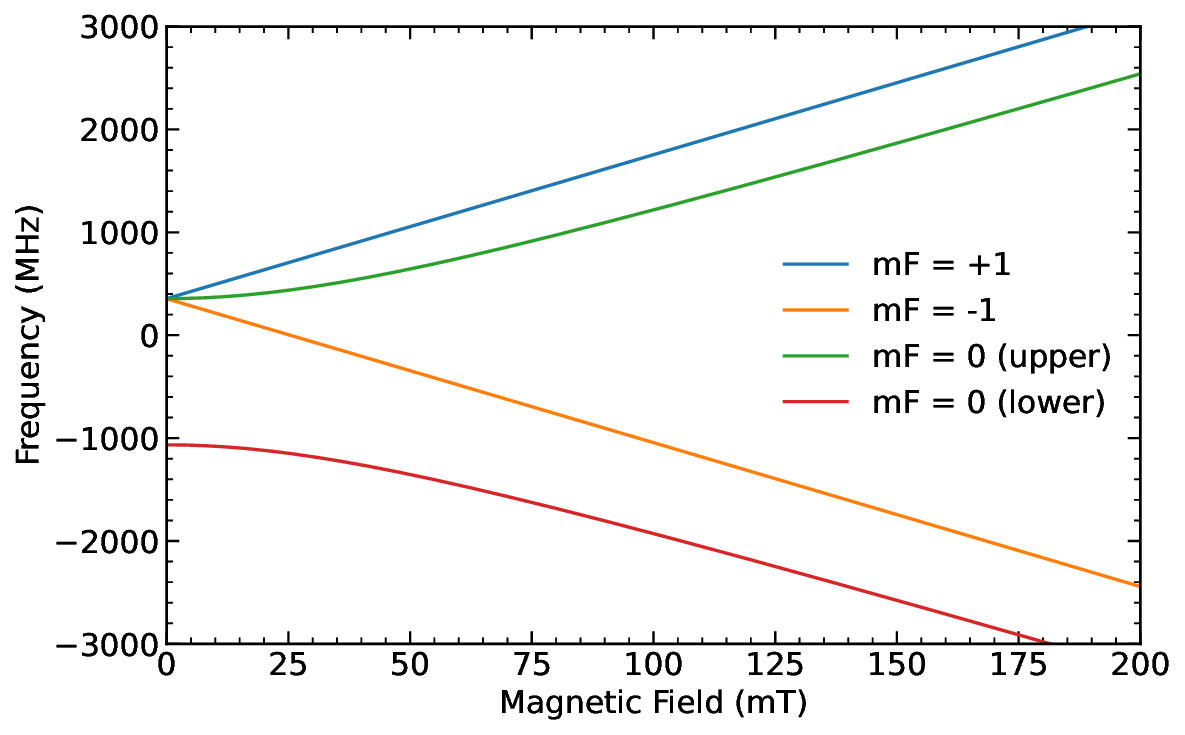}
    \caption{Hydrogen}
    \label{fig:appendix_H}
  \end{subfigure}
  \hfill
  \begin{subfigure}[b]{0.48\textwidth}
    \centering
    \includegraphics[width=\textwidth,height=4.0cm]{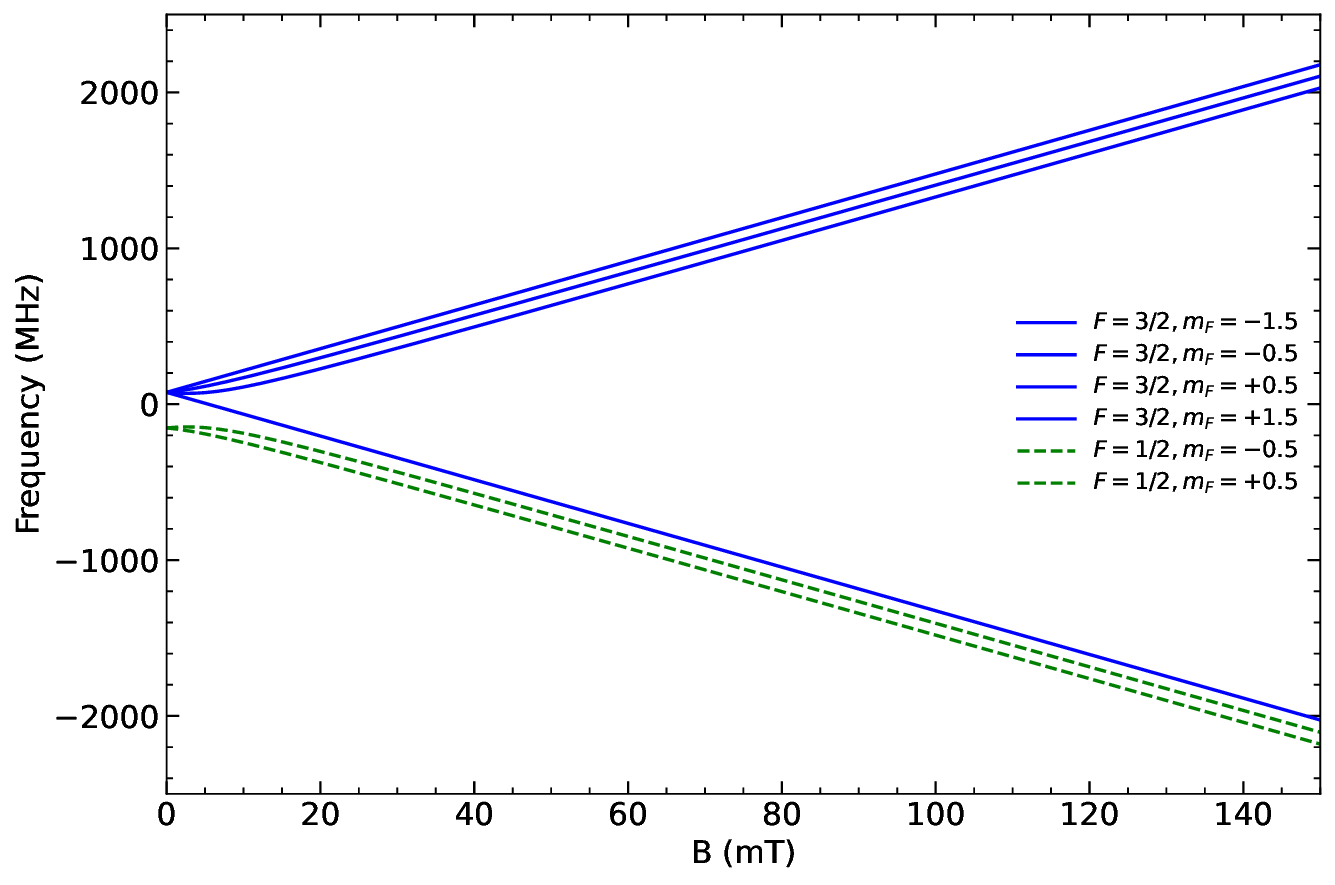}
    \caption{$^{6}$Li}
    \label{fig:appendix_Li6}
  \end{subfigure}

  \vspace{1em}

  \begin{subfigure}[b]{0.48\textwidth}
    \centering
    \includegraphics[width=\textwidth,height=4.0cm]{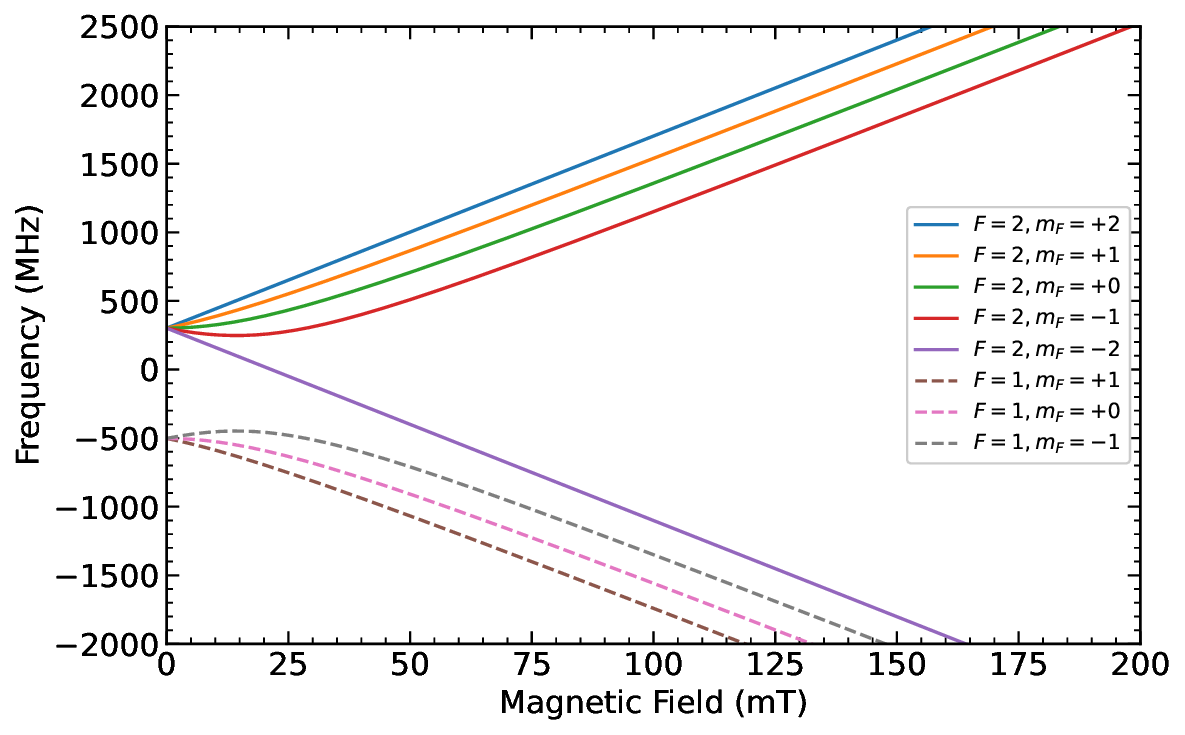}
    \caption{$^{7}$Li}
    \label{fig:appendix_Li7}
  \end{subfigure}
  \hfill
  \begin{subfigure}[b]{0.48\textwidth}
    \centering
    \includegraphics[width=\textwidth]{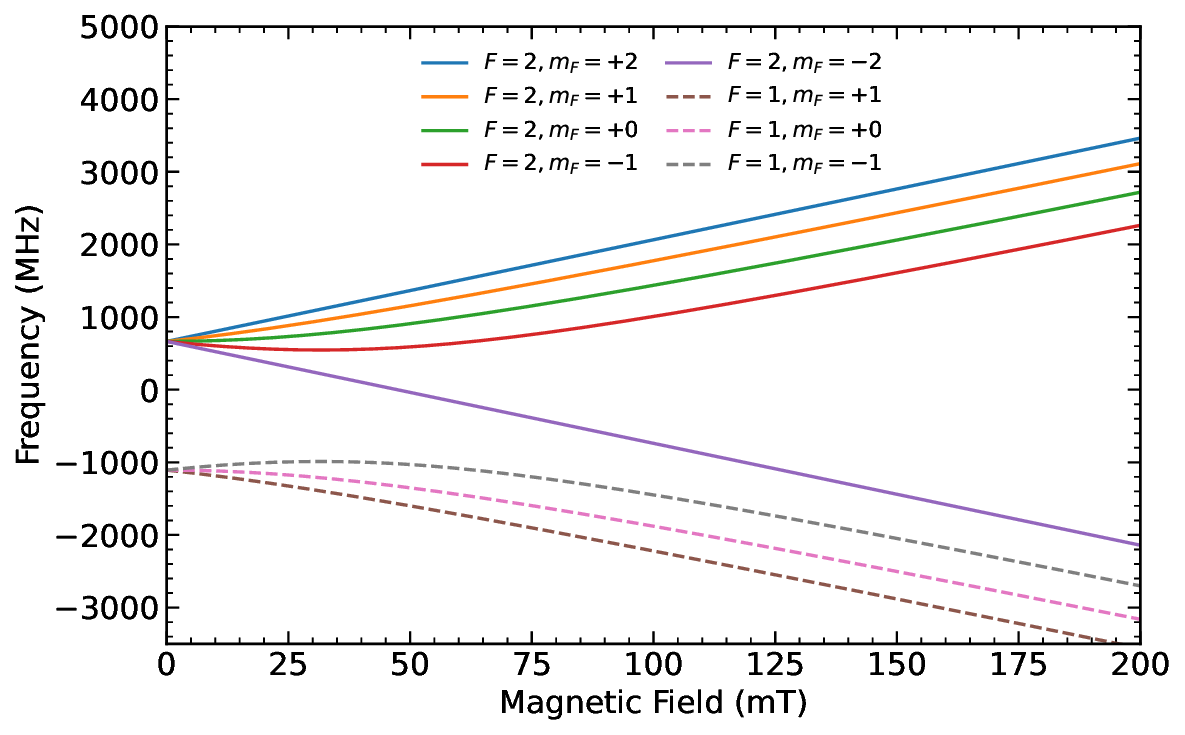}
    \caption{$^{23}$Na}
    \label{fig:appendix_Na}
  \end{subfigure}

  \vspace{1em}

  \begin{subfigure}[b]{0.48\textwidth}
    \centering
    \includegraphics[width=\textwidth,height=4.0cm]{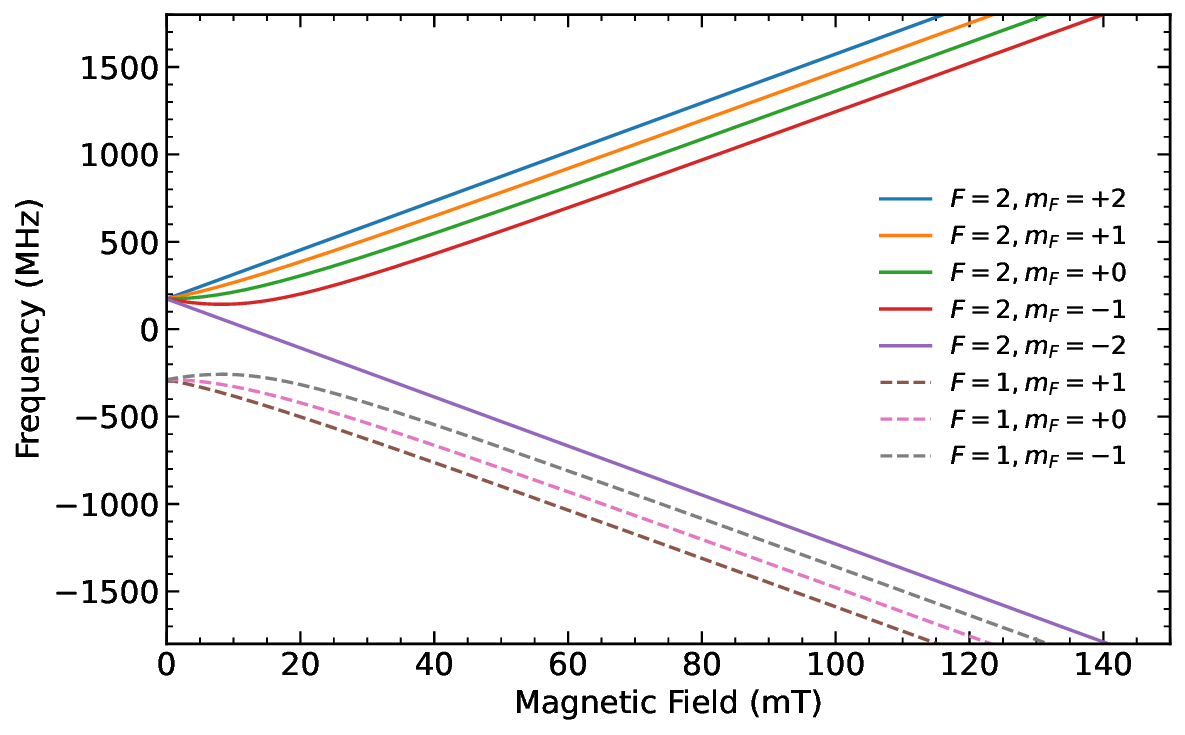}
    \caption{$^{39}$K}
    \label{fig:appendix_K}
  \end{subfigure}
  \hfill
  \begin{subfigure}[b]{0.48\textwidth}
    \centering
    \includegraphics[width=\textwidth]{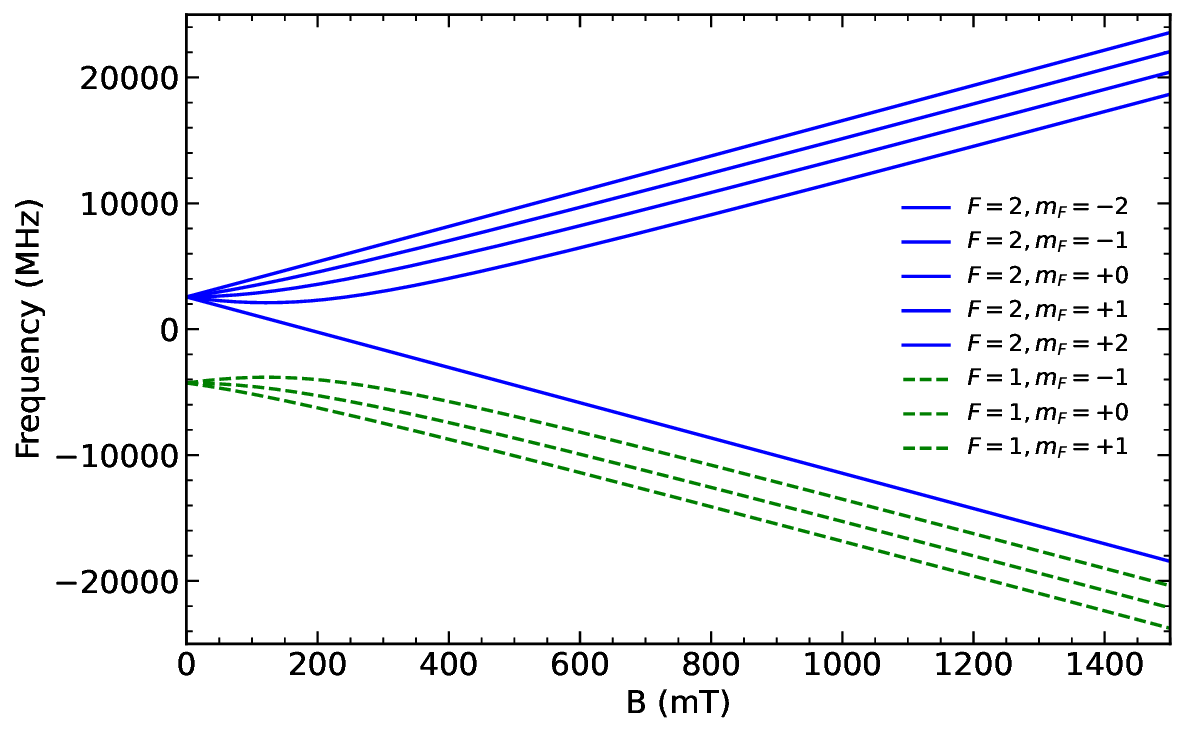}
    \caption{$^{87}$Rb}
    \label{fig:appendix_Rb87}
  \end{subfigure}

 \caption{VQD-estimated energy levels of hydrogen and representative alkali isotopes as a function of the applied magnetic field.}
  \label{fig:appendix_breit_rabi_all}
\end{figure}
\clearpage
\begin{table*}[t]
\centering
\caption{Comparison of VQD eigenfrequencies and analytical Breit--Rabi theoretical frequencies (in MHz) for the hyperfine eigenstates of hydrogen across representative magnetic fields $B$, with absolute error $\Delta\nu = |\nu_{\mathrm{VQD}} - \nu_{\mathrm{BR}}|$ and sweep-wide summary metrics over all 40 field steps ($0\text{--}200\text{ mT}$).}
\label{tab:vqd_breit_rabi}
\resizebox{\textwidth}{!}{%
\begin{tabular}{r ccc ccc ccc ccc}
\toprule
\multirow{2}{*}{$B$ (mT)} &
\multicolumn{3}{c}{$m_F = +1$} &
\multicolumn{3}{c}{$m_F = -1$} &
\multicolumn{3}{c}{$m_F = 0$ (upper)} &
\multicolumn{3}{c}{$m_F = 0$ (lower)} \\
\cmidrule(lr){2-4} \cmidrule(lr){5-7} \cmidrule(lr){8-10} \cmidrule(lr){11-13}
& VQD & BR & Error & VQD & BR & Error & VQD & BR & Error & VQD & BR & Error \\
\midrule
  0.0 &  355.10 &  355.10 & $9.09\times 10^{-9}$ &   355.10 &   355.10 & $1.16\times 10^{-8}$ &  355.10 &  355.10 & $7.99\times 10^{-9}$ & $-1065.30$ & $-1065.30$ & $2.82\times 10^{-8}$ \\
  5.1 &  426.67 &  426.85 & $1.85\times 10^{-1}$ &   283.35 &   283.35 & $1.63\times 10^{-7}$ &  358.92 &  358.74 & $1.85\times 10^{-1}$ & $-1068.94$ & $-1068.94$ & $4.83\times 10^{-7}$ \\
 25.6 &  713.85 &  713.85 & $1.01\times 10^{-6}$ &    $-3.65$ &    $-3.65$ & $7.59\times 10^{-8}$ &  441.06 &  441.06 & $1.02\times 10^{-6}$ & $-1151.26$ & $-1151.26$ & $1.95\times 10^{-6}$ \\
 51.3 & 1072.60 & 1072.60 & $5.71\times 10^{-8}$ &  $-362.40$ &  $-362.40$ & $9.70\times 10^{-8}$ &  656.00 &  656.00 & $1.15\times 10^{-7}$ & $-1366.20$ & $-1366.20$ & $2.79\times 10^{-9}$ \\
 76.9 & 1431.35 & 1431.35 & $1.75\times 10^{-8}$ &  $-721.14$ &  $-721.14$ & $1.77\times 10^{-7}$ &  937.09 &  937.09 & $3.20\times 10^{-7}$ & $-1647.29$ & $-1647.29$ & $4.21\times 10^{-8}$ \\
102.6 & 1790.09 & 1790.09 & $2.12\times 10^{-8}$ & $-1079.89$ & $-1079.89$ & $2.66\times 10^{-7}$ & 1249.94 & 1249.94 & $2.86\times 10^{-7}$ & $-1960.14$ & $-1960.14$ & $4.37\times 10^{-10}$ \\
128.2 & 2148.84 & 2148.84 & $3.52\times 10^{-8}$ & $-1438.64$ & $-1438.64$ & $3.44\times 10^{-7}$ & 1579.20 & 1579.20 & $2.59\times 10^{-7}$ & $-2289.40$ & $-2289.40$ & $7.99\times 10^{-10}$ \\
153.8 & 2507.59 & 2507.59 & $2.45\times 10^{-8}$ & $-1797.39$ & $-1797.39$ & $4.07\times 10^{-7}$ & 1917.75 & 1917.75 & $4.36\times 10^{-7}$ & $-2627.95$ & $-2627.95$ & $1.56\times 10^{-8}$ \\
179.5 & 2866.34 & 2866.34 & $6.31\times 10^{-8}$ & $-2156.14$ & $-2156.14$ & $4.75\times 10^{-7}$ & 2261.99 & 2261.99 & $4.96\times 10^{-7}$ & $-2972.19$ & $-2972.19$ & $2.21\times 10^{-8}$ \\
200.0 & 3153.34 & 3153.34 & $2.08\times 10^{-8}$ & $-2443.14$ & $-2443.14$ & $5.35\times 10^{-7}$ & 2540.11 & 2540.11 & $6.06\times 10^{-7}$ & $-3250.31$ & $-3250.31$ & $1.47\times 10^{-8}$ \\
\midrule
MAE    & \multicolumn{3}{c}{$4.63\times 10^{-3}$} & \multicolumn{3}{c}{$2.79\times 10^{-7}$} & \multicolumn{3}{c}{$4.62\times 10^{-3}$} & \multicolumn{3}{c}{$2.88\times 10^{-7}$} \\
MaxErr & \multicolumn{3}{c}{$1.85\times 10^{-1}$} & \multicolumn{3}{c}{$5.35\times 10^{-7}$} & \multicolumn{3}{c}{$1.85\times 10^{-1}$} & \multicolumn{3}{c}{$2.82\times 10^{-6}$} \\
\bottomrule
\end{tabular}%
}
\end{table*}
\section*{Declarations}

\subsection*{Funding}

M. Rohith gratefully acknowledges the financial support provided for this research by the Anusandhan National Research Foundation (ANRF), Department of Science and Technology (DST), Government of India, under the State University Research Excellence (SURE) scheme (Grant No. SUR/2022/003354).

\subsection*{Author contributions}

M. Rohith conceived and designed the study, formulated the problem, contributed to material preparation, and revised the manuscript. M. R. Sree Devi performed the computations, data analysis, and material preparation. A. Ashik contributed to the data analysis. All authors read and approved the final manuscript.

\bibliography{Main-reference}
\end{document}